\documentclass[twocolumn]{aastex702}

\shortauthors{Le Bourdais et al.}
\usepackage{graphicx}
\usepackage{natbib}
\usepackage[utf8]{inputenc}

\usepackage{verbatim}

\newcommand{\teff}{$T_{\rm eff}$}
\newcommand{\logg}{$\log g$}
\newcommand{\mcvz}{$M_{\rm CVZ}$}
\newcommand{\sdssj}{SDSS\,J0738+1835}
\newcommand{\gd}{GD\,424}
\usepackage{CJK}
\begin{document}

\begin{CJK*}{UTF8}{gbsn}
\title{Assessing the Robustness of Polluted White Dwarf Analyses I: A new look at SDSS\,J0738+1835 and GD\,424}

\correspondingauthor{\'{E}rika Le Bourdais}
\email{erika.le.bourdais@umontreal.ca}

\author[orcid=0000-0002-3307-1062,sname='Le Bourdais']{\'{E}rika Le Bourdais}
\affiliation{Trottier Institute for Research on Exoplanets, D\'epartment de physique, Universit\'e de Montr\'eal, Ave. Th\'er\`ese-Lavoie-Roux Montr\'eal, QC H2V 0B3, Canada}
\affiliation{Centre de recherche en astrophysique du Qu\'ebec, Montr\'eal, QC, Canada}
\affiliation{Observatoire du Mont-M\'egantic, Montr\'eal, QC, Canada}
\email{erika.le.bourdais@umontreal.ca}

\author[orcid=0000-0002-3553-9474]{Laura K. Rogers}
\affiliation{Gemini Observatory/NOIRLab, 950 N. Cherry Ave, Tucson, AZ 85719, USA}
\email{laura.rogers@noirlab.edu}

\author[orcid=0000-0003-4609-4500]{Patrick Dufour}
\affiliation{Trottier Institute for Research on Exoplanets, D\'epartment de physique, Universit\'e de Montr\'eal, Ave. Th\'er\`ese-Lavoie-Roux Montr\'eal, QC H2V 0B3, Canada}
\affiliation{Centre de recherche en astrophysique du Qu\'ebec, Montr\'eal, QC, Canada}
\affiliation{Observatoire du Mont-M\'egantic, Montr\'eal, QC, Canada}
\email{patrick.dufour@umontreal.ca}

\author[orcid=0000-0003-0105-5540,sname='Buchan']{Andrew M. Buchan}
\affiliation{Department of Physics, University of Warwick, Gibbet Hill Road, Coventry CV4 7AL, UK}
\email{andy.buchan@warwick.ac.uk}

\author[0000-0001-5854-675X]{Beth L. Klein}
\affiliation{Department of Physics and Astronomy, University of California, Los Angeles, Los Angeles, CA 90095-1562, USA}
\email{kleinb@astro.ucla.edu}

\author[0000-0003-0475-9375]{Lo\"ic Albert}
\affiliation{Trottier Institute for Research on Exoplanets, D\'epartment de physique, Universit\'e de Montr\'eal, Ave. Th\'er\`ese-Lavoie-Roux Montr\'eal, QC H2V 0B3, Canada}
\affiliation{Centre de recherche en astrophysique du Qu\'ebec, Montr\'eal, QC, Canada}
\affiliation{Observatoire du Mont-M\'egantic, Montr\'eal, QC, Canada}
\email{loic.albert@umontreal.ca}

\author[orcid=0000-0001-9834-7579]{Carl Melis}
\affiliation{Center for Astrophysics and Space Sciences, University of California, San Diego, CA 92093-0424, USA}
\email{cmelis@ucsd.edu}

\author[orcid=0000-0002-8808-4282]{Siyi Xu (许\CJKfamily{bsmi}偲\CJKfamily{gbsn}艺)} 
\affiliation{Gemini Observatory/NOIRLab, 950 N. Cherry Ave, Tucson, AZ 85719, USA}
\email{siyi.xu@noirlab.edu}

\author[0000-0002-8070-1901]{Amy Bonsor}
\affiliation{Institute of Astronomy, University of Cambridge, Madingley Road, Cambridge CB3 0HA, UK}
\email{abonsor@ast.cam.ac.uk}

\author[0000-0003-1036-795X]{Marc G. Brouwers}
\affiliation{Institute of Astronomy, University of Cambridge, Madingley Road, Cambridge CB3 0HA, UK}
\email{mgbrouwers@gmail.com}

\author[0000-0002-1783-8817]{John Debes}
\affiliation{Space Telescope Science Institute, 3700 San Martin Drive, Baltimore, MD 21218, USA}
\email{debes@stsci.edu}

\author[0000-0002-5908-1488]{Markus Kissler-Patig}
\affiliation{European Space Agency - European Space Astronomy Centre, Camino Bajo del Castillo, s/n., 28692 Villanueva de la Canada, Madrid, Spain}
\email{Markus.Kissler-Patig@esa.int}

\author[orcid=0009-0008-7425-8609]{Sabrina Poulsen}
\affiliation{Homer L. Dodge Department of Physics and Astronomy, University of Oklahoma, 440 W. Brooks St, Norman, OK 73019, USA}
\email{sabrina.r.poulsen-1@ou.edu}

\begin{abstract} %Max 250 words

We present revised atmospheric parameters and elemental abundances for two highly polluted helium-dominated white dwarfs, GD\,424 and SDSS\,J0738+1835, using new observations to assess the robustness of previous analyses. For \sdssj, previously studied before the availability of Gaia parallaxes, we combine Gaia astrometry with new Keck HIRES spectroscopy to reassess its atmospheric parameters and chemical composition. For \gd, new Keck HIRES and HST/COS. We show that including GALEX ultraviolet photometry significantly reduces the uncertainties on \teff\ for both stars, providing essential temperature constraints that optical photometry alone cannot supply. Despite substantial revisions to the atmospheric parameters, the relative abundance patterns remain largely consistent with previous determinations, supporting the robustness of the inferred chemical patterns. The HST/COS spectrum of \gd\ reveals C, P, and S, bringing the total number of detected metals to 16. The exceptionally low carbon abundance in \gd\ implies that the accreted parent body was strongly carbon-depleted and the abundance can be explained entirely by convective dredge-up during the DB-to-DQ transition, in which case the accreted material would be even more carbon-poor. An optical-ultraviolet discrepancy in the oxygen abundance nevertheless limits our assessment of the parent body's water content. For \sdssj, the updated estimates of the mass mixed within the stellar envelope almost double, firmly establishing the mass in the minor planet range. These results illustrate the stability of relative abundance patterns while highlighting the sensitivity of inferred accreted masses and geological interpretations to the adopted stellar parameters.

\end{abstract}


\section{Introduction} \label{sec:intro}

Polluted white dwarfs provide one of the most powerful means of probing the bulk composition of exoplanetary material through the chemical composition of their atmospheres. Owing to the high surface gravity of white dwarfs, heavy elements rapidly diffuse out of the atmosphere on timescales much shorter than the stellar cooling age, leaving the atmosphere otherwise chemically pristine. Consequently, when rocky bodies such as asteroids, dwarf planets, or the remnants of differentiated worlds are tidally disrupted and accreted, the resulting atmospheric metal pollution provides a direct record of the bulk composition of the accreted material \citep[e.g.,][]{jura_extrasolar_2014,xu_chemistry_2024}.

The growing number of detailed optical and ultraviolet spectroscopic analyses of polluted white dwarfs is enabling population studies of the composition of extrasolar planetary material. The reliability of these studies depends on the accuracy and consistency of the underlying abundance determinations. As new observations and improved atmospheric models become available, revisiting previously analyzed systems is therefore essential to assess the robustness of their inferred compositions and identify potential systematic biases.

Gaia parallaxes \citep{gaia_collaboration_gaia_2016}, combined with photometry and evolutionary models, now provide independent constraints on white dwarf radii and surface gravities. Before Gaia, \logg\ was commonly fixed at a canonical value or inferred from spectral line profiles and ionization equilibria. \citet{coutu_analysis_2019} demonstrated how relaxing the assumption of a fixed surface gravity can affect the derived atmospheric parameters. Although the resulting abundance changes are generally modest, these independent constraints warrant revisiting earlier analyses, particularly for objects such as \sdssj, whose parameters relied strongly on metal ionization equilibria.

Ultraviolet observations provide complementary constraints on both atmospheric parameters and chemical composition. GALEX photometry extends the wavelength coverage beyond the optical, improving the sensitivity of photometric fits to \teff. Ultraviolet spectroscopy with the Hubble Space Telescope (HST) provides access to volatile elements such as C, N, O, P, and S that are often inaccessible or poorly constrained in optical spectra. Volatile detections and upper limits are critical for distinguishing parent-body types (water-rich, carbon-rich, volatile-depleted), for reconstructing the processing history of planetary material such as volatile loss and even help answer questions about the habitability of exoplanets \citep{rogers_seven_2024}.

Together, these advances motivate a reanalysis of two highly polluted helium-rich white dwarfs, \sdssj\ and \gd, since helium-rich white dwarfs tend to show more metallic spectral lines. For \sdssj, Gaia astrometry and new Keck HIRES spectroscopy allow us to revisit the atmospheric parameters and abundances derived before Gaia \citep{dufour_detailed_2012}. For \gd, new optical and HST ultraviolet spectra extend the range of elements accessible to abundance measurements. We also incorporate GALEX photometry to better constrain \teff\ for both stars. These observations allow us to assess the robustness of previous abundance determinations and their implications for the accreted planetary material. We briefly summarize the previous analyses of each star below.

\subsection{GD 424}\label{intro:gd424}

\citet{izquierdo_gd_2021} analyzed \gd\ using Sloan Digital Sky Survey (SDSS) and Pan-STARRS photometry together with optical spectroscopy from the Intermediate Dispersion Spectrograph and Imaging System (ISIS) on the William Herschel Telescope (R$\approx$3000) and the High Resolution Echelle Spectrometer (HIRES) on the W. M. Keck Telescope (R$\approx$37,000). The parameters derived from the photometric and spectroscopic methods differed, leading the authors to adopt a hybrid fit that yielded \teff~= $16,560 \pm 75$\,K, \logg~= $8.25 \pm 0.02$, and $\log$(H/He)~= $-3.65 \pm 0.03$. They interpreted the unusually high hydrogen abundance as evidence of accretion of water-rich material. They also detected 11 metals (O, Mg, Al, Si, Ca, Ti, Cr, Mn, Fe, and Ni), with an abundance pattern broadly consistent with CI chondrites and bulk Earth.

\subsection{\sdssj}\label{intro:j0738}

\citet{dufour_discovery_2010} first identified \sdssj\ as an exceptionally polluted helium-rich white dwarf in SDSS spectroscopy. The analysis by \citet{dufour_discovery_2010} highlighted the importance of including metals in the atmospheric structure and used metal ionization equilibria to constrain the atmospheric parameters in the absence of a parallax measurement. A subsequent analysis with Keck HIRES spectroscopy yielded \teff~= $13,950 \pm 100$\,K and \logg~= $8.40 \pm 0.2$, reproducing the neutral and singly ionized Mg and Fe lines simultaneously \citep{dufour_detailed_2012}. This study detected 14 metals (O, Na, Mg, Al, Si, Ca, Sc, Ti, V, Cr, Mn, Fe, Co, and Ni). The inferred abundance pattern showed a depletion of refractory elements and an enhancement of volatile elements relative to bulk Earth, with the refractory depletion possibly indicating the removal of crustal material from a differentiated parent body.

In this paper, we revisit the atmospheric parameters and elemental abundances of both stars using newly available data. Section \ref{sec:obs} describes the observations, and Section \ref{sec:methods} presents our atmospheric analysis methods. We report the revised atmospheric parameters in Section \ref{sec:params} and the photospheric abundances in Section \ref{sec:abundances}. Section \ref{sec:discussion} discusses the implications for the composition and mass of the accreted material, and \ref{sec:conclusion} summarizes our conclusions.

\section{observations}\label{sec:obs}
This analysis combines new high-resolution optical spectroscopy of both white dwarfs and new far-ultraviolet spectroscopy of \gd\ with archival photometry and astrometry. All spectroscopic and photometric data used in this work is summarized in Tables~\ref{tab:observations} and~\ref{tab:photometry}.

\subsection{Keck HIRES}\label{ssec:obs}

High-resolution optical spectroscopy of \gd\ was obtained on 2020 October 7 and 8 with the High Resolution Echelle Spectrometer \citep[HIRES,][]{vogt_hires_1994} on the Keck\,I telescope. The blue ($2\times 3400$\,s) and red ($2\times 3000$\,s) collimators were used both resulting in a spectral resolution of $R\simeq 37,000$. The blue end of the spectrum was coadded with the 2019 data of \citet{izquierdo_gd_2021} to increase the signal-to-noise ratio. 

\sdssj\ was re-observed on 2025 February 20 using the blue collimator in a single 3600\,s exposure. The reduced spectrum spans $\lambda \simeq 3130-5990$\,\AA\ with a spectral resolution of $R\simeq 37,000$. The data is paired with the 2011 HIRES spectrum analyzed by \citet{dufour_detailed_2012} in order to compare the abundances obtained from the two epochs. 

Data reduction of all HIRES data was performed using the \textsc{makee} pipeline and then continuum normalized, following \citet{klein_chemical_2010}. The individual echelle orders were merged via a weighted average where they overlapped.

\subsection{HST/COS}
Far-ultraviolet spectroscopy of \gd\ was taken with the Cosmic Origins Spectrograph \citep[COS,][]{green_cosmic_2012} on the Hubble Space Telescope (HST) under program 17185 (PI: L. Rogers). Two visits were executed on 2023 April 6 and October 24, for a total of 8883\,s over five orbits. The G130M grating was selected with a central wavelength of 1291\,\AA, covering 1130 to 1430\,\AA\ at $R\simeq 18{,}000$, with a gap of 20\,\AA\ between the two detector segments. 

Both visits were reduced using the \textsc{calcos} pipeline and co-added to increase SNR. Because the visits were taken six months apart, we treated them as independent measurements for the abundances quoted in Table~\ref{tab:abn_gd424} to enable more lines being fitted in the average abundance. 

\sdssj\ has no ultraviolet spectrum. With a GALEX FUV magnitude of 19.5, it is too faint to observe at medium resolution with HST. Although low-resolution spectroscopy may be feasible, the resolving power of the HST/STIS low-resolution modes is insufficient to reliably characterize diagnostic features such as the \ion{C}{2} doublet near 1335\,\AA.

\subsection{Low-resolution spectroscopy}

We use the extended red wavelength coverage of the spectrum of \gd\ published by \citet{kilic_100_2025} from the OSMOS instrument at the Datrhmouth-MIT Observatory to constrain the hydrogen abundance through H$\alpha$. %The observed line and our best-fitting model are shown in Figure \ref{fig:fit_gd424_opt}.

\begin{deluxetable*}{lccccccc}[ht]
\tablecaption{Spectroscopic observations.\label{tab:observations}}
 \tablehead{\colhead{Star}&\colhead{Data}&\colhead{Instrument}&\colhead{Wavelength}&\colhead{Exposure}&\colhead{Resolution}&\colhead{Source}\\
 & & & Coverage (\AA) & (s) & 
 }
 \startdata
 \sdssj& 2025 February 20 & Keck HIRESb & 3100--5990 & 3600 & 37,000 & This work\\
 & 2011 March 23 & Keck HIRESb & 3100--5990 & 4 $\times$ 3000 & 37,000 & \citet{dufour_detailed_2012}\\
 & 2011 March 19 & MagE & 3200--10050 & 2 $\times$ 1200 & $\approx$ 8000 & \citet{dufour_detailed_2012}\\
 & 2010 March 19 & MMT Blue & 3170--4100 & 6540 & $\approx$ 6000 & \citet{dufour_detailed_2012}\\
 \hline
 \gd& 2020 October 08 & Keck HIRESb & 3100--5990 & 2 $\times$ 3400 & 37,000 & This work\\
 & 2020 October 07 & Keck HIRESr & 4700--9000 & 3000 & 37,000 & This work\\
 & 2023 April 06 & HST COS/FUV & 1150--1430 & 4026 & 18,000 & This work\\
 & 2023 October 24 & HST COS/FUV & 1150--1430 & 4857 & 18,000 & This work\\
 & 2019 January 09 & Keck HIRESb & 3130--5940 & 3 $\times$ 1800 & 37,000 & \citet{izquierdo_gd_2021}\\
 & 2020 December 5& MDM OSMOS & 3975--6865 & 600 & 1600 & \citet{kilic_100_2025}\\
 \enddata
\end{deluxetable*}

\subsection{Photometry and astrometry}
We adopt Gaia DR3 parallaxes for both stars \citep{gaia_collaboration_gaia_2016}. At distances of 92\,pc for \gd\ and 172\,pc for \sdssj, interstellar extinction is small, but we nevertheless correct the photometry for its effects.

For both stars, we use photometry from SDSS ($ugriz$), Pan-STARRS DR2 ($grizy$), and GALEX (FUV and NUV). \citet{izquierdo_gd_2021} excluded GALEX photometry from the analysis of \gd\ because of concerns about metal line blanketing. Our models account for this effect, allowing us to include these ultraviolet measurements. We quantify their impact on the atmospheric parameter determination in Section~\ref{ssec:galex}.

\begin{deluxetable}{lcc}
 \tablecaption{Photometric and astrometric data. \label{tab:photometry}}
 \tablehead{\colhead{Observation}&\colhead{\gd}&\colhead{\sdssj}}
 \startdata
 Parallax\tablenotemark{a} (mas) & $10.8904 \pm 0.0369$ & $5.8256 \pm 0.1441$\\
 E(B-V) & 0.004 & 0.008\\
 \hline
 $GALEX$ FUV & $16.722 \pm 0.032$ & $19.479 \pm 0.118$\\
 $GALEX$ NUV & $16.211 \pm 0.013$ & $18.420 \pm 0.052$\\
 SDSS $u$ & $16.074 \pm 0.006$\tablenotemark{b} & $17.530 \pm 0.010$\\
 SDSS $g$ & $16.054 \pm 0.003$\tablenotemark{b} & $17.568 \pm 0.005$\\
 SDSS $r$ & $16.363 \pm 0.003$\tablenotemark{b} & $17.830 \pm 0.006$\\
 SDSS $i$ & $16.606 \pm 0.004$\tablenotemark{b} & $18.090 \pm 0.008$\\
 SDSS $z$ & $16.890 \pm 0.012$\tablenotemark{b} & $18.304 \pm 0.025$\\
 PS2 $g$ & $16.133 \pm 0.006$ & $17.610 \pm 0.005$\\
 PS2 $r$ & $16.374 \pm 0.002$ & $17.846 \pm 0.003$\\
 PS2 $i$ & $16.642 \pm 0.003$ & $18.087 \pm 0.009$\\
 PS2 $z$ & $16.886 \pm 0.005$ & $18.312 \pm 0.018$\\
 PS2 $y$ & $17.042 \pm 0.008$ & $18.516 \pm 0.024$\\
 \enddata
\tablenotetext{a}{Astrometric excess noise has been added in quadrature to the Gaia DR3 quoted parallax uncertainty.} \tablenotetext{b}{Default published SDSS magnitudes (model magnitudes, see Section \ref{ssec:sdss_photo} for a discussion on the SDSS photometry for \gd).}
\end{deluxetable}

\subsubsection{The SDSS $u$-band of \gd}\label{ssec:sdss_photo}

The SDSS $u$-band magnitude of \gd\ listed in Table~\ref{tab:photometry} is 0.181\,mag fainter than the value adopted by \citet{izquierdo_gd_2021} ($15.893 \pm 0.032$), whereas the $griz$ magnitudes agree. This difference arises from the use of SDSS model magnitudes in our table and PSF magnitudes in the 2021 analysis. For point sources, these measurements should normally agree closely for an isolated point source, prompting us to investigate the discrepancy.

\begin{figure}[]
 \centering
 \includegraphics[width=\linewidth,trim={0 0 9.35cm 0},clip]{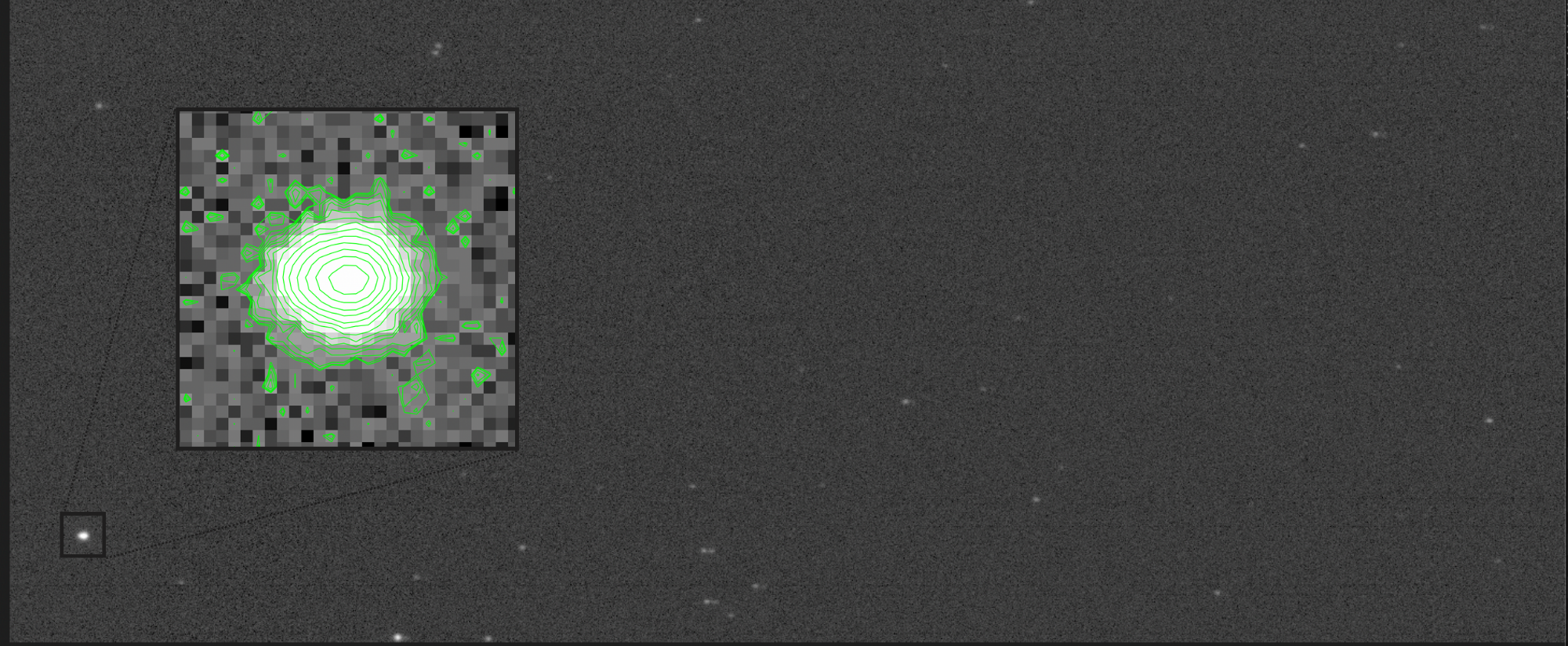}
 \includegraphics[width=\linewidth,trim={0 0 9.35cm 0},clip]{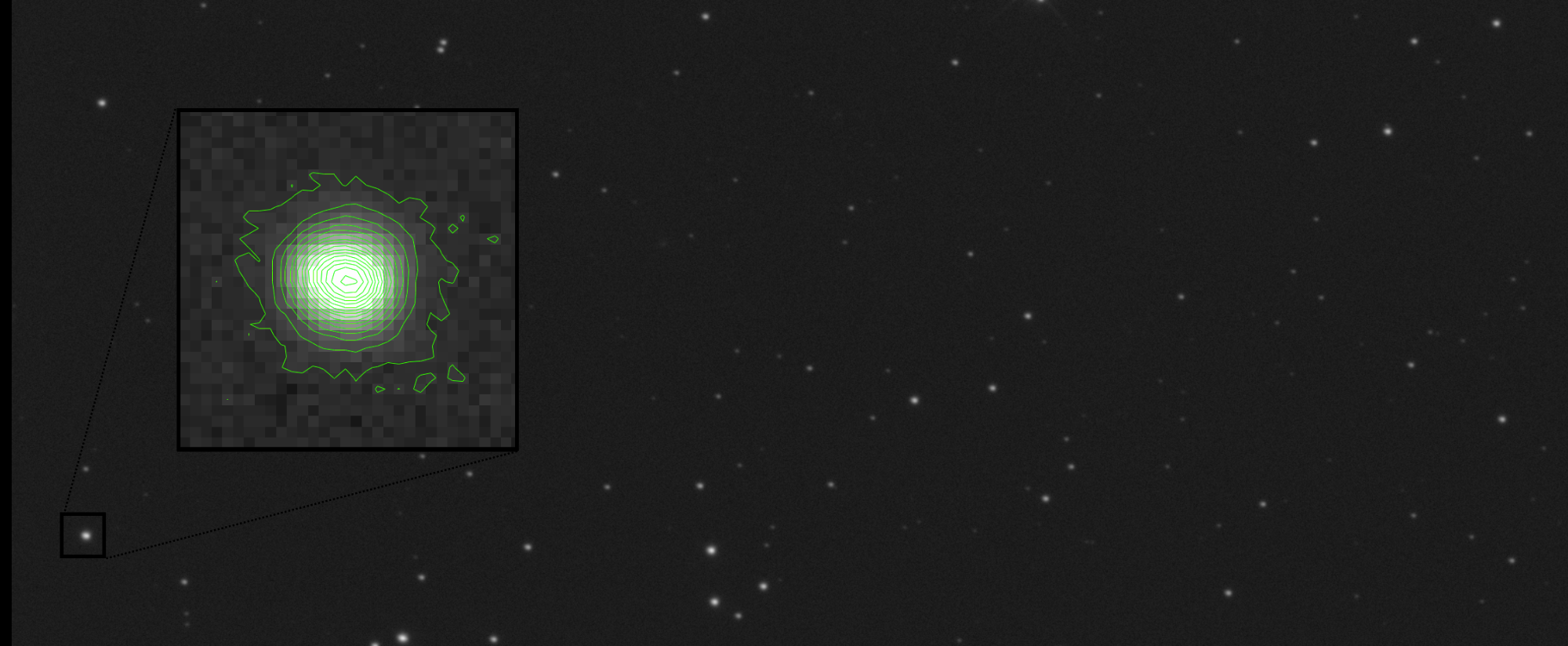}
 \caption{Extracted $u$-band (top) and $g$-band (bottom) images of the field surrounding \gd, highlighting the doubling of all the targets in the $u$ frame (lower right corner of the image). The cutout of \gd\ shows the shape of the star (green contours) in the exposures used to extract the magnitudes. The black column on the left side of the image is the edge of the original frame.}
 \label{fig:ds9}
\end{figure}

Inspection of the individual SDSS images revealed systematically doubled stars in the $u$-band image field, attributed to atmospheric refraction (M. Blanton 2022, private communication). The resulting elongated, irregular profile of \gd\ (see Figure~\ref{fig:ds9}) compromises the photometric flux extraction. Quality flags also indicate potentially unreliable sky subtraction and possible saturation. We therefore consider neither the PSF nor the model $u$-band magnitude reliable and exclude this band from the fit. Our adopted parameters for \gd\ are derived from SDSS $griz$ and GALEX photometry.

\section{Methods}\label{sec:methods}

\subsection{Atmospheric Parameters}\label{ssec:param}
We determine the atmospheric parameters following the photometric method of \citet{coutu_analysis_2019}. Briefly, the magnitudes listed in Table~\ref{tab:photometry} are converted into average fluxes and fitted with model atmospheres using a $\chi^2$ minimization procedure, with \teff\ and the solid angle $\pi R_{\rm WD}^2/D^2$ as free parameters.

We begin with a pure-helium photometric fit and use the resulting parameters to estimate the hydrogen and calcium abundances from the spectrum. We then repeat the photometric fit interpolating in the H and metal-polluted model grids of \citet{coutu_analysis_2019}, in which calcium sets the overall metal abundance and the remaining metals are included in chondritic proportions. Although the atmospheric composition affects the emergent flux distribution, small changes in individual metal abundances around our final solution do not significantly alter the photometrically derived \teff\ and \logg. The atmospheric parameters are therefore robust against modest uncertainties in the detailed metal abundance pattern. Specifying the hydrogen abundance and the overall metal content captures the principal opacity contributions that shape the spectral energy distribution, allowing \teff\ and solid angle $\pi R_{\rm WD}^2/D^2$ to be constrained without first determining the complete abundance pattern. We iterate between the photometric fit and the spectroscopic determination of hydrogen and calcium until their abundances change by less than 0.1~dex between successive iterations. Combining \teff\ with the distance inferred from the Gaia parallax, we obtain the stellar radius. We then use the mass-radius relation from the STELUM evolutionary models \citep{bedard_spectral_2020}, evaluated at the fitted \teff, to determine the stellar mass and hence the surface gravity, $g=GM_{\rm WD}/R_{\rm WD}^2$.

\subsection{Photospheric Abundances}\label{ssec:abn}

With \teff\ and \logg\ fixed at their photometric values, we calculate grids of synthetic spectra and determine the abundances of all detected elements by fitting the locally continuum-normalized observations, following \citet{dufour_detailed_2012}. The initial atmospheric structure is calculated using the hydrogen and calcium abundances determined from the first pure Helium initial fit, with the remaining metals in chondritic proportions. Once a satisfactory fit is obtained, we recalculate the atmospheric structure using the final abundances and explicitly verify that the changes relative to the initial structure are negligible, ensuring that the adopted structure is consistent with the inferred composition.

For \gd, we derive and report the optical and ultraviolet abundances separately to assess potential discrepancies between the two wavelength ranges (Section~\ref{sec:gd424}). For \sdssj, the 2011 and 2025 HIRES spectra agree within 5\%, and we therefore use both spectra to determine the final abundances. The absence of measurable changes between epochs is consistent with the long metal sinking timescales in this star.

We adopt the updated STELUM metal sinking timescales from \citet{buchan_exogeological_2025}, hereafter STELUM timescales, that accounts for variable convective overshoot\footnote{The updated STELUM sinking timescales are publicly available in the Montreal White Dwarf Database.} and calculate steady-state accretion rates following \citet{koester_accretion_2009}. Since the accretion phase is uncertain, we infer parent-body abundance ratios under both build-up and steady-state assumptions.

\section{Atmospheric Parameters}\label{sec:params}
\subsection{Revised parameters}\label{ssec:revised_param}

In light of the additional observations and the photometric issues identified above, we redetermine the atmospheric parameters of both stars from scratch using similar approach to that adopted in recent analyses of polluted white dwarfs \citep{klein_discovery_2021,doyle_new_2023}. Of particular importance here, we incorporate GALEX ultraviolet photometry and exclude the unreliable SDSS $u$-band measurement for \gd. This approach also ensures consistency with recent abundance studies and allows us to assess how revised atmospheric parameters affect the inferred composition of the accreted material. Our photometric fits are shown in Figure~\ref{fig:photometry}, and the adopted parameters are listed in Table~\ref{tab:param}. We find for both stars lower effective temperatures and surface gravities than previously reported. We first examine the observational and modeling choices that constrain these solutions, before discussing the differences from earlier determinations.

\subsection{The importance of GALEX photometry}\label{ssec:galex}
GALEX photometry provides important temperature constraints for these two stars. At \teff\ $\gtrsim 12,000$\,K, the optical bandpasses lie redward of the peak of the spectral energy distribution and sample only the Rayleigh-Jeans tail, which is less sensitive to temperature. Optical photometry alone therefore allows a relatively broad range of \teff, whereas the GALEX FUV and NUV measurements substantially impose constraints because of the substantial portion of the star's integrated flux contained in these bandpasses.

\begin{figure}
 \centering
 \includegraphics[width=\linewidth]{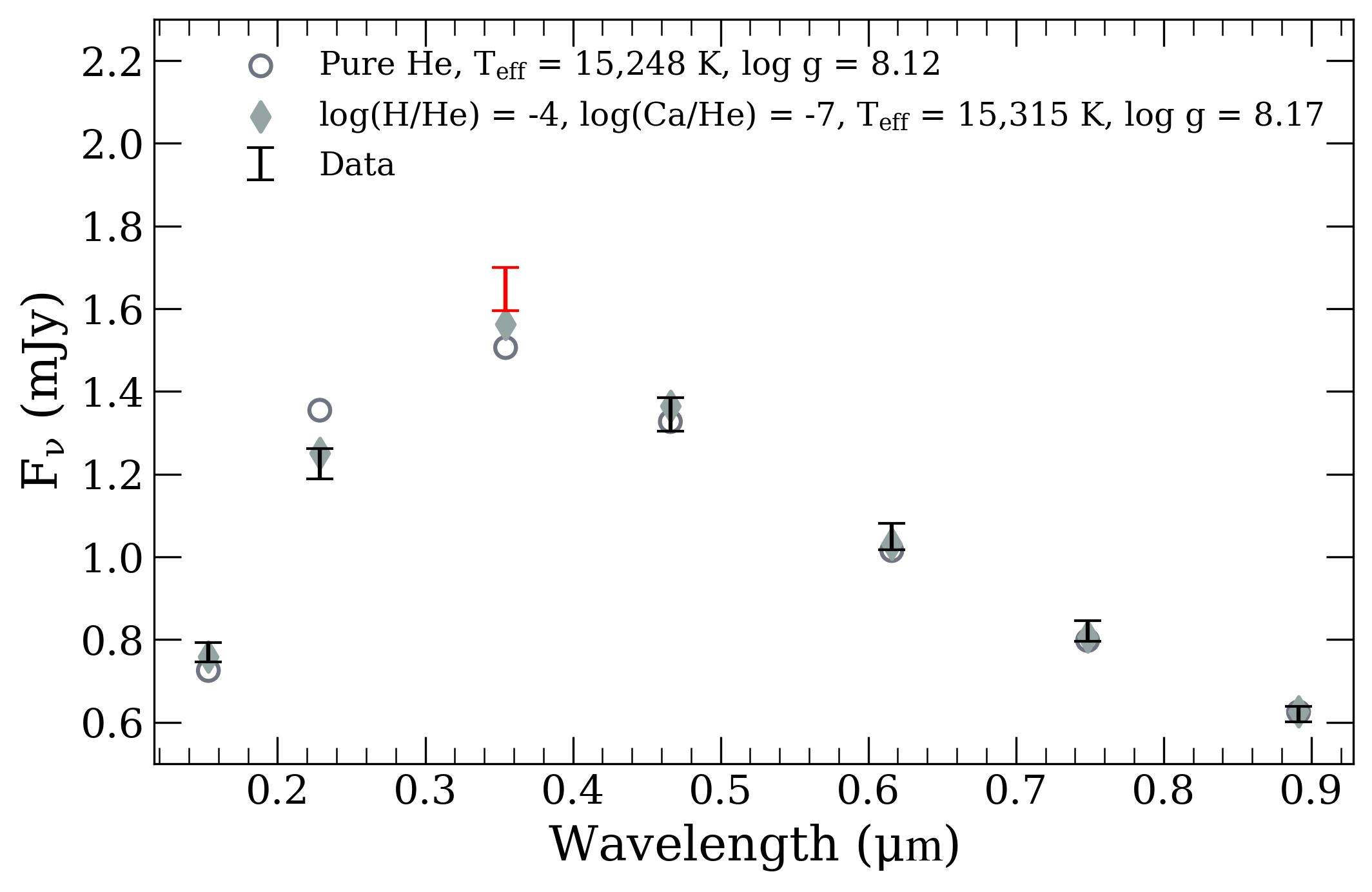}
 \includegraphics[width=\linewidth]{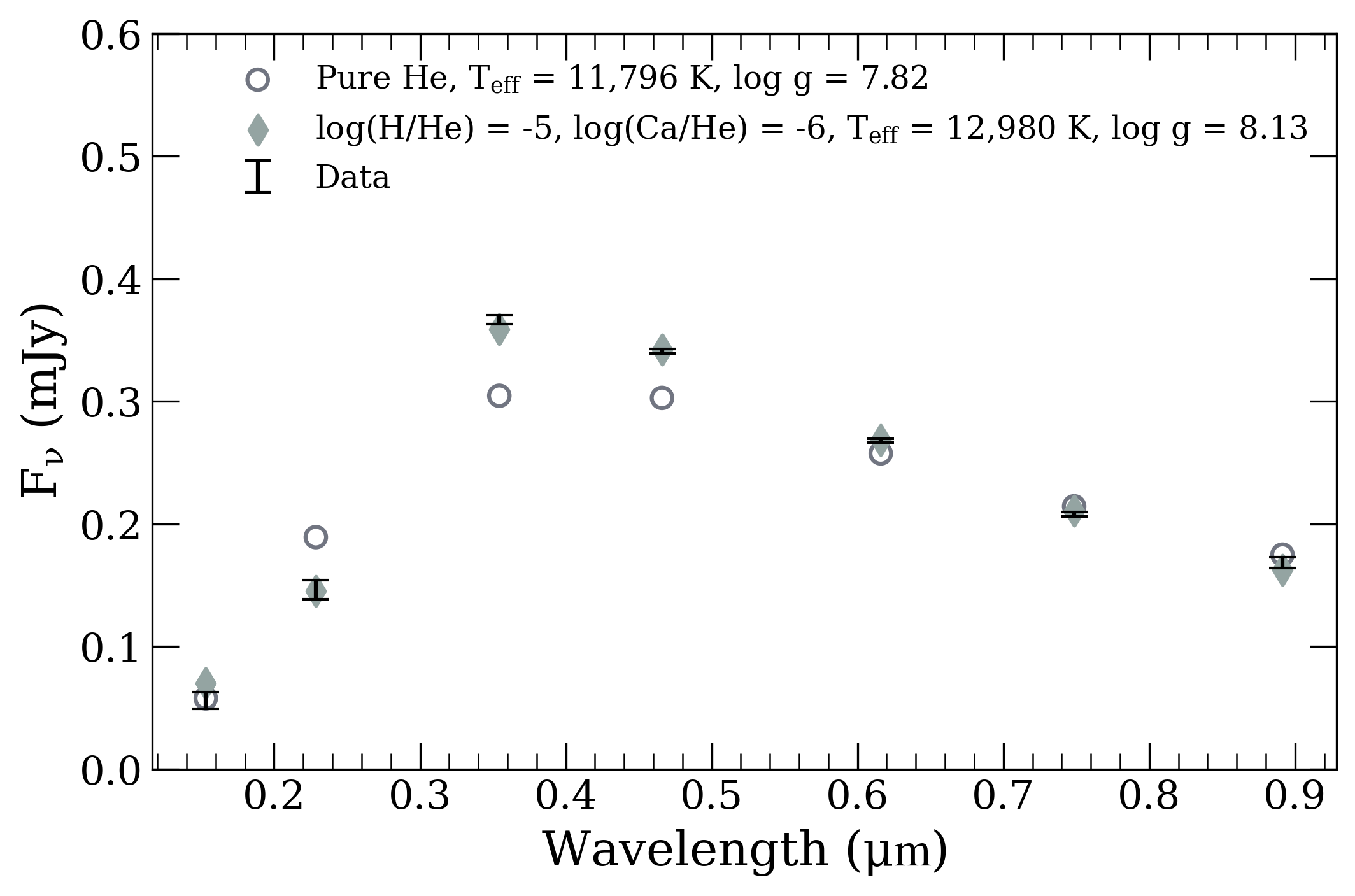}
 \caption{Photometric fit for \gd\ (top) using SDSS $griz$ + GALEX, and \sdssj\ (bottom) using SDSS $ugriz$ + GALEX. The photometric data is plotted as error bars. Our best-fit model (gray diamonds) is compared to a pure helium model (open circles). The data excluded from the fit are colored in red.}
 \label{fig:photometry}
\end{figure}

The use of ultraviolet photometry nevertheless requires models that account for metal line blanketing. Metals can strongly suppress the ultraviolet flux and redistribute energy toward longer wavelengths, which motivated \citet{izquierdo_gd_2021} to exclude GALEX measurements from their photometric analysis of \gd. Our models include this opacity in a self-consistent way, allowing us to incorporate these measurements in the photometric fits. As shown in Figure~\ref{fig:photometry}, the resulting models reproduce the observed FUV and NUV fluxes of both stars, whereas the pure-helium models overpredict the NUV flux.

To quantify the contribution of GALEX photometry, we refitted both stars using several combinations of Pan-STARRS ($grizy$) and SDSS ($ugriz$ and $griz$) photometry, with and without the ultraviolet measurements. We performed these tests with both pure-helium models and models containing hydrogen and metals at abundances close to our adopted solutions. The results are listed in Tables~\ref{tab:test_photo-grizgriz} and \ref{tab:test_photo-grizgriz_j0738} for \gd\ and \sdssj, respectively.

Including GALEX photometry consistently reduces the formal uncertainty on \teff\ to approximately 200 K, largely independent of the optical survey used. Without ultraviolet photometry, the uncertainties are typically around 1000\,K and can approach 2500\,K, depending on the bandpasses and atmospheric composition. The fitted temperatures also become more sensitive to the choice of optical data. Including GALEX data points thus improves both the precision of the temperature determination and its consistency across optical datasets.

The effect of atmospheric composition differs between the two stars. For \gd, pure-helium and metal-polluted models yield similar parameters when GALEX is included. This weak dependence is consistent with helium remaining the main electron donor and primary opacity source near \teff\ $\sim 15,000$\,K for $\log(\mathrm{H/He})<-3$ \citep{blouinCarbonDredgeupRequired2023}. Without the ultraviolet constraints, however, the fitted temperatures can differ substantially, although their uncertainties are also much larger. For the cooler \sdssj, including hydrogen and metals changes the inferred \teff\ by roughly 1000\,K even when GALEX is included, demonstrating the importance of accounting for atmospheric composition.

These tests illustrate the value of combining ultraviolet photometry with appropriate atmospheric models when determining the parameters of warm polluted white dwarfs. They also motivate revisiting previous analyses that omitted available GALEX measurements, particularly where temperature-sensitive metal ionization equilibria affect the abundance determination.

\subsection{Comparison with previous parameters}
For \gd, our effective temperature is approximately 1600\,K lower than the photometric value of $16,913 \pm 285$\,K reported by \citet{izquierdo_gd_2021}. This difference exceeds the systematic temperature uncertainty of 485\,K estimated by \citet{izquierdo_systematic_2023} for fits based on SDSS and Pan-STARRS photometry. Their corresponding estimated systematic uncertainty for \logg\ is 0.05\,dex. Although \citet{izquierdo_gd_2021} ultimately adopted a hybrid photometric-spectroscopic solution, we reproduce their photometric parameters within the uncertainties when using the same photometric measurements. This agreement indicates that our revised photometric solution primarily reflects the adopted data, particularly the inclusion of GALEX and the exclusion of the unreliable SDSS $u$-band, rather than differences in the fitting procedure.

For \sdssj, the earlier analyses were performed prior to the availability of a parallax measurement. \citet{dufour_discovery_2010} initially fitted absorption lines using a grid spanning \teff~= 13,000--16,000,K, \logg~=~7.5--9.0, and $\log$(Ca/He) between $-7.0$ and $-5.5$. Matching the neutral and singly ionized metal lines favored a high surface gravity. The subsequent analysis by \citet{dufour_detailed_2012} explored a narrower range, \teff~=~13,300--13,900\,K and \logg~=~8.3--8.7, guided by the earlier solution and its uncertainties.

Our new Gaia-constrained photometric solution is approximately 1000\,K cooler and 0.27\,dex lower in \logg\ than the 2012 determination, exceeding its quoted uncertainties of 100\,K and 0.2\,dex, respectively. This revised solution lies outside the restricted parameter space explored in \citet{dufour_detailed_2012}. The initial parameter estimates and subsequent narrowing of the grid therefore prevented the earlier fitting procedure from reaching this solution, leading it to converge on a local minimum solution at higher temperature and gravity. This comparison highlights the limitations of the earlier parameter search and uncertainty estimates, and the value of having access to an independent parallax measurement.

\begin{deluxetable}{lcc}\label{tab:param}
\tablecaption{Stellar Parameters adopted for \gd\ and \sdssj. The cooling age, mass and radius were derived from the fitted parameters using \citet{bedard_spectral_2020} white dwarf evolutionary models. The convection zone masses \mcvz\ are from the updated models published in \citet{buchan_exogeological_2025} that are publicly available in the Montreal White Dwarf Database\footnote{\url{https://www.montrealwhitedwarfdatabase.org/evolution.html}}.}
\tablehead{\colhead{Parameter}& \colhead{\gd}& \colhead{\sdssj}}
\startdata
\teff & $15,315 \pm 180$ & $12,980\pm 245$\\
\logg & $8.17 \pm 0.02$& $8.13\pm0.02$\\
Spectral type & DBAZ & DBZA \\
$M_{\rm WD}$ ($M_{\odot}$)& $0.695 \pm 0.017$ & $0.667 \pm 0.023$\\
$R_{\rm WD}~(R_\odot)$ & $0.0113 \pm 0.0002$ & $0.0116 \pm 0.0003$\\
$D$ (pc)& $91.82 \pm 0.31$ & $171.66 \pm 4.15$\\
Cooling age (Gyr) & $0.2532 \pm 0.0122$& $0.3812 \pm 0.0164$\\
log(\mcvz) ($M_{\rm WD}$) &$-5.880$ &$-5.385$\\
\enddata
\end{deluxetable}

\begin{deluxetable*}{lcc|cc}[ht]
\tablehead{\colhead{Bandpasses}& \multicolumn{2}{c}{Pure He}&\multicolumn{2}{c}{H + He + Z}\\
 & \teff\ (K) & \logg\ & \teff\ (K) & \logg\ 
}
\tablecaption{Photometric fit for \gd\ in different combinations of bandpasses. The H + He + Z used the nearest values for log(H/He) and log(Ca/He). \label{tab:test_photo-grizgriz}}
\startdata
SDSS $ugriz$ + GALEX & $15,220 \pm 210$ & $8.11 \pm 0.02$ & $15,290 \pm 180$ & $8.16 \pm 0.02$ \\ 
SDSS $griz$ + GALEX & $15,250 \pm 210$ & $8.12 \pm 0.02$ & $15,315 \pm 180$ & $8.17 \pm 0.02$ \\
SDSS $ugriz$ & $16,615 \pm 1605$ & $8.23 \pm 0.10$ & $16,070 \pm 2125$ & $8.23 \pm 0.12$ \\ 
SDSS $griz$ & $15,625 \pm 1705$ & $8.15 \pm 0.10$ & $13,925 \pm 2450$ & $8.11 \pm 0.14$ \\
PS $grizy$ + GALEX & $15,310 \pm 200$ & $8.14 \pm 0.02$ & $15,375 \pm 175$ & $8.19 \pm 0.02$ \\
PS $grizy$ & $15,215 \pm 1360$ & $8.12 \pm 0.08$ & $12,855 \pm 1755$ & $8.02 \pm 0.11$ \\
\enddata
\end{deluxetable*}

\begin{deluxetable*}{lcc|cc}[ht]
\tablehead{\colhead{Bandpasses}& \multicolumn{2}{c}{Pure He}&\multicolumn{2}{c}{H + He + Z}\\
 & \teff\ (K) & \logg\ & \teff\ (K) & \logg\ 
}
\tablecaption{Same as Table~\ref{tab:test_photo-grizgriz}, but for the photometric date of \sdssj. \label{tab:test_photo-grizgriz_j0738}}
\startdata
SDSS $ugriz$ + GALEX & $11,980 \pm 220$ & $7.79 \pm 0.04$ & $12,980 \pm 245$ & $8.13 \pm 0.02$ \\ 
SDSS $griz$ + GALEX & $11,740 \pm 230$ & $7.78 \pm 0.04$ & $12,810 \pm 235$ & $8.04 \pm 0.03$ \\
SDSS $ugriz$ & $14,655 \pm 835$ & $8.10 \pm 0.07 $ & $13,790 \pm 980$ & $8.13 \pm 0.06$ \\ 
SDSS $griz$ & $15,065 \pm 1475$ & $ 8.14 \pm 0.10 $ & $13,830 \pm 2150$ & $8.13 \pm 0.11$ \\
PS $grizy$ + GALEX & $11,910 \pm 225$ & $7.83 \pm 0.04$ & $ 12,865 \pm 230 $ & $8.06 \pm 0.03 $ \\
PS $grizy$ & $15,500 \pm 1455$ & $8.19 \pm 0.10$ & $14,000 \pm 2330 $ & $8.16 \pm 0.12$ \\
\enddata
\end{deluxetable*}

\section{Photospheric Abundances}\label{sec:abundances}

Using the atmospheric parameters adopted in Section~\ref{sec:params}, we fit the spectral lines of all detected elements following the procedure described in Section~\ref{ssec:abn}. The resulting photospheric abundances and inferred steady-state accretion rates are reported in Tables~\ref{tab:abn_gd424} and \ref{tab:abn_j0738}. Our best-fitting synthetic spectra are compared with the observations in Figure~\ref{fig:fit_j0738} for \sdssj\ and Figures~\ref{fig:fit_gd424_uv} and \ref{fig:fit_gd424_opt} for the ultraviolet and optical spectra of \gd, respectively. Below, we discuss the abundance determinations and their comparison with previous results. The implications of the relative abundance patterns for the accreted material are explored in Section~\ref{sec:discussion}.

\begin{deluxetable*}{lcccccc|cccc}[ht]\label{tab:abn_gd424}
\tablecaption{Photospheric abundances, sinking timescales, accretion rates and masses for \gd\ from this work and \citet{izquierdo_gd_2021} for comparison (see their Tables 4 and 5). The abundances of \citet{izquierdo_gd_2021} were determined using a Keck spectrum, except for H and O which were determined using the William Herschel Telescope. The sinking timescales, $\tau_{\rm B}$ and $\tau_{\rm K}$, are the STELUM and Koester timescales respectively. Both timescales grids assume convective overshoot. Accretion rates were calculated following \citet{koester_accretion_2009}, assuming steady-state and using $\tau_{\rm B}$.}
\tablehead{& \multicolumn{6}{c}{This work} & \multicolumn{4}{c}{\citet{izquierdo_gd_2021}}\\
 & \multicolumn{2}{c}{log(Z/He)} &$\log\tau_{\rm S}$& $\log\tau_{\rm K}$ & $\dot{M}$& $M$ & log(Z/He) & $\log \tau$ & $\dot{M}$ & $M$ \\
Z& Optical&UV&(yrs)&(yrs)&(g s$^{-1}$)&(g)&&(yrs)&(g s$^{-1}$)&(g)
}
\startdata
H & $-3.69 \pm 0.10$ & \nodata & \nodata &\nodata &\nodata & $9.37 \times 10^{22}$& $-3.65 \pm 0.03$&\nodata& \nodata& \nodata\\
C\tablenotemark{*} & \nodata& $-8.66 \pm 0.10$ & 5.85 & 5.88&$5.08\times 10^5$ & $1.20\times 10^{19}$& \nodata&\nodata& \nodata& \nodata\\
O & $-4.51 \pm 0.10$ & $-4.92 \pm 0.10$ & 5.79 & 5.81 & $1.16\times 10^{10}$ & $2.25\times 10^{23}$ & $-4.59 \pm\ 0.12$ & 5.09 & $6.34\times10^9$ & $2.43\times10^{22}$\\
Na & $-6.84 \pm 0.20$ & \nodata & 5.77 & 5.68 & $7.89\times 10^7$ & $1.51\times 10^{21}$ & $< -6.5$ & 4.96 & $<1.5\times10^8$ & $<4.3\times 10^{20}$\\
Mg & $-5.20 \pm 0.10$ & $-5.18 \pm 0.10$ & 5.79 & 5.69 & $3.55\times 10^9$ & $6.98\times 10^{22}$ & $-5.15 \pm\ 0.04$ & 4.96 & $3.6\times 10^9$ & $1.02\times 10^{22}$\\
Al & $-6.37 \pm 0.10$ & $-6.46 \pm 0.10$ & 5.78 & 5.65 & $2.75 \times 10^8$ & $5.24\times 10^{21}$ & $-6.3 \pm\ 0.1$ & 4.91 & $3.1\times10^8$ & $8\times10^{20}$\\
Si & $-5.30 \pm 0.10$ & $-5.18 \pm 0.19$ & 5.79 & 5.66 & $3.29\times 10^9$ & $6.41\times 10^{22}$ & $-5.29 \pm 0.04$ & 4.92 & $3.3\times 10^9$ & $8.5\times 10^{21}$\\
P & \nodata & $-7.68 \pm 0.10$ & 5.75 & \nodata & $1.48\times 10^7$ & $2.95 \times 10^{20}$ & \nodata & \nodata & \nodata & \nodata\\
S & \nodata & $-6.49 \pm 0.15$ & 5.71 & \nodata & $2.51\times 10^8$ & $4.72\times 10^{21}$ & \nodata & \nodata & \nodata & \nodata\\ 
Ca & $-6.27 \pm 0.11$ & \nodata & 5.59 & 5.55& $7.93\times 10^8$ & $9.80\times 10^{21}$ & $-6.15 \pm 0.05$ & 4.81 & $8.3\times 10^8$ & $1.7\times 10^{21}$\\
Sc & $-9.66 \pm 0.13$ & \nodata & 5.55 & \nodata & $3.87\times 10^5$ & $4.48 \times 10^{18}$ & \nodata & \nodata & \nodata & \nodata\\
Ti & $-8.01 \pm 0.10$ & \nodata & 5.55 & 5.47 & $1.91 \times 10^7$ & $2.13\times 10^{20}$ & $-7.78^{+0.08}_{-0.09}$ & 4.73 & $3\times 10^7$ & $5\times 10^{19}$\\
V & $-8.84 \pm 0.10$ & \nodata & 5.54 & \nodata & $3.04\times 10^{6}$ & $3.35 \times 10^{19}$ & \nodata & \nodata & \nodata & \nodata\\
Cr & $-7.33 \pm 0.10$ & \nodata & 5.56 & 5.45 &$9.65\times 10^7$ & $1.11\times 10^{21}$& $-7.19^{+0.07}_{-0.06}$&4.70&$1.2\times 10^8$&$2.0\times 10^{20}$\\
Mn & $-7.73 \pm 0.10$ & $-7.64 \pm 0.22$ & 5.56 & \nodata&$4.07\times 10^7$ & $4.66\times 10^{20}$ & $-7.64^{+0.06}_{-0.07}$&4.68&$5\times 10^7$&$7\times 10^{19}$\\
Fe & $-5.65 \pm 0.12$ & $-5.55 \pm 0.19$ & 5.58 & 5.43 &$4.55\times 10^{9}$ & $5.69\times 10^{22}$& $-5.53^{+0.10}_{-0.12}$&4.68&$6.4\times 10^{9}$&$9.8\times 10^{21}$\\
Ni & $-6.93 \pm 0.10$ & $-7.01 \pm 0.10$ & 5.60 & 5.42 &$2.51\times 10^8$ & $3.14\times 10^{21}$& $-6.93 \pm\ 0.10$&4.68&$2.7 \times 10^8$&$4.1\times 10^{20}$\\
\hline
\hline
Total & & & & &$2.48\times10^{10}$ & $4.42\times 10^{23}$ & & & $2.14\times 10^{10}$ & $6.98\times 10^{22}$
\enddata
\tablenotetext{*}{Abundance likely due to convective dredge-up (see Section \ref{sssec:carbon} for a complete discussion).}
\end{deluxetable*}

\begin{deluxetable*}{lccccc|cccc}[ht]\label{tab:abn_j0738}
\tablecaption{Same as Table \ref{tab:abn_gd424}, but for \sdssj.
}

\tablehead{ & \multicolumn{5}{c}{This work}&\multicolumn{4}{c}{\citet{dufour_detailed_2012}}\\
Z&log(Z/He)&$\log\tau_{\rm S}$& $\log\tau_{\rm K}$&$\dot{M}$&$M$&log(Z/He)&$\log\tau$& $\dot{M}$&$M$\\
 & & (yrs) & (yrs) & (g s$^{-1}$) & (g) & & (yrs) & (g s$^{-1}$) & (g)
}
\startdata
H & $-5.82 \pm 0.10$&\nodata & \nodata & \nodata & 2.08 $\times 10^{21}$& $-5.73\pm 0.17$ & \nodata & \nodata & $3.10 \times10^{20}$\\
O & $-4.19\pm0.15$ & 6.19 & 6.18& $2.87\times10^{10}$ & $1.40\times10^{24}$&$-3.81 \pm 0.19$ & 5.24 & $7.40 \times 10^{10}$ & $4.08 \times 10^{23}$\\
Na & $-6.62\pm0.11$ & 6.18& 6.06& $1.60\times10^8$ & $7.58\times10^{21}$&$-6.36\pm 0.16$&5.24&$3.02\times 10^8$&$1.64\times 10^{21}$\\
Mg & $-4.91\pm0.08$ & 6.20& 6.06& $8.10\times10^{9}$ & $4.04\times10^{23}$&$-4.68\pm 0.07$&5.26&$1.46\times 10^{10}$&$8.33\times10^{22}$\\
Al & $-6.47\pm0.11$ & 6.19& 6.02 & $2.55\times10^8$ & $1.239\times10^{22}$&$-6.39 \pm 0.11$&5.24 & $3.25\times10^8$ & $1.79\times 10^{21}$\\
Si & $-5.03\pm0.15$ & 6.21& 6.03& $6.89\times10^{9}$ & $3.54\times10^{23}$&$-4.90 \pm 0.16$&5.25 & $1.04\times 10^{10}$& $5.80\times 10^{22}$\\
Ca & $-6.62\pm0.09$ & 6.02& 5.93& $4.04\times10^8$ & $1.32\times10^{22}$& $-6.23 \pm 0.15$&5.04&$1.12\times 10^9$&$3.91\times 10^{21}$\\
Sc & $-10.10\pm0.07$ &5.96 &\nodata& $1.69\times10^5$ & $4.86\times10^{18}$& $-9.55 \pm 0.18$&5.01&$6.38\times 10^5$&$2.05\times10^{18}$\\
Ti & $-8.26\pm0.08$ &5.95&5.84 &$1.29\times10^7$ & $3.61\times10^{20}$& $-7.95\pm0.11$&5.01&$2.78\times10^{7}$&$8.87\times10^{19}$ \\
V & $-8.76\pm0.09$ &5.94 & \nodata&$4.38\times10^6$ & $1.20\times10^{20}$& $-8.50 \pm0.17$&5.01&$8.31\times10^6$&$2.65\times10^{19}$ \\
Cr & $-7.11\pm0.07$&5.95 &5.82 & $1.95\times10^8$ & $5.53\times10^{21}$& $-6.76\pm 0.12$&5.03&$4.48\times10^8$&$1.49\times10^{21}$\\
Mn & $-7.56\pm0.04$ &5.95&\nodata & $7.31\times10^7$ & $2.07\times10^{21}$& $-7.11\pm0.11$&5.03&$2.07\times10^8$&$6.93\times10^{20}$\\
Fe & $-5.29\pm0.07$ &5.97& 5.80& $1.31\times10^{10}$ & $3.87\times10^{23}$& $-4.98\pm 0.09$&5.05&$2.71\times10^{10}$&$9.49\times10^{22}$\\
Co & $-8.06\pm0.11$&5.97& \nodata& $2.38\times10^7$ & $7.04\times10^{20}$& $-7.76\pm 0.19$&5.04&$4.79\times10^7$&$1.65\times10^{20}$\\
Ni & $-6.56\pm0.07$ &6.00& 5.79& $7.04\times10^8$ & $2.22\times10^{22}$&$-6.31\pm 0.10$&5.06&$1.30\times10^9$&$4.72\times10^{21}$\\
\hline
\hline
Total & & & & $5.86\times10^{10}$ & $2.61\times 10^{24}$ & & &$1.30\times10^{11}$&$6.59\times10^{23}$
\enddata
\end{deluxetable*}

\begin{figure*}
 \centering
 \includegraphics[width=\linewidth]{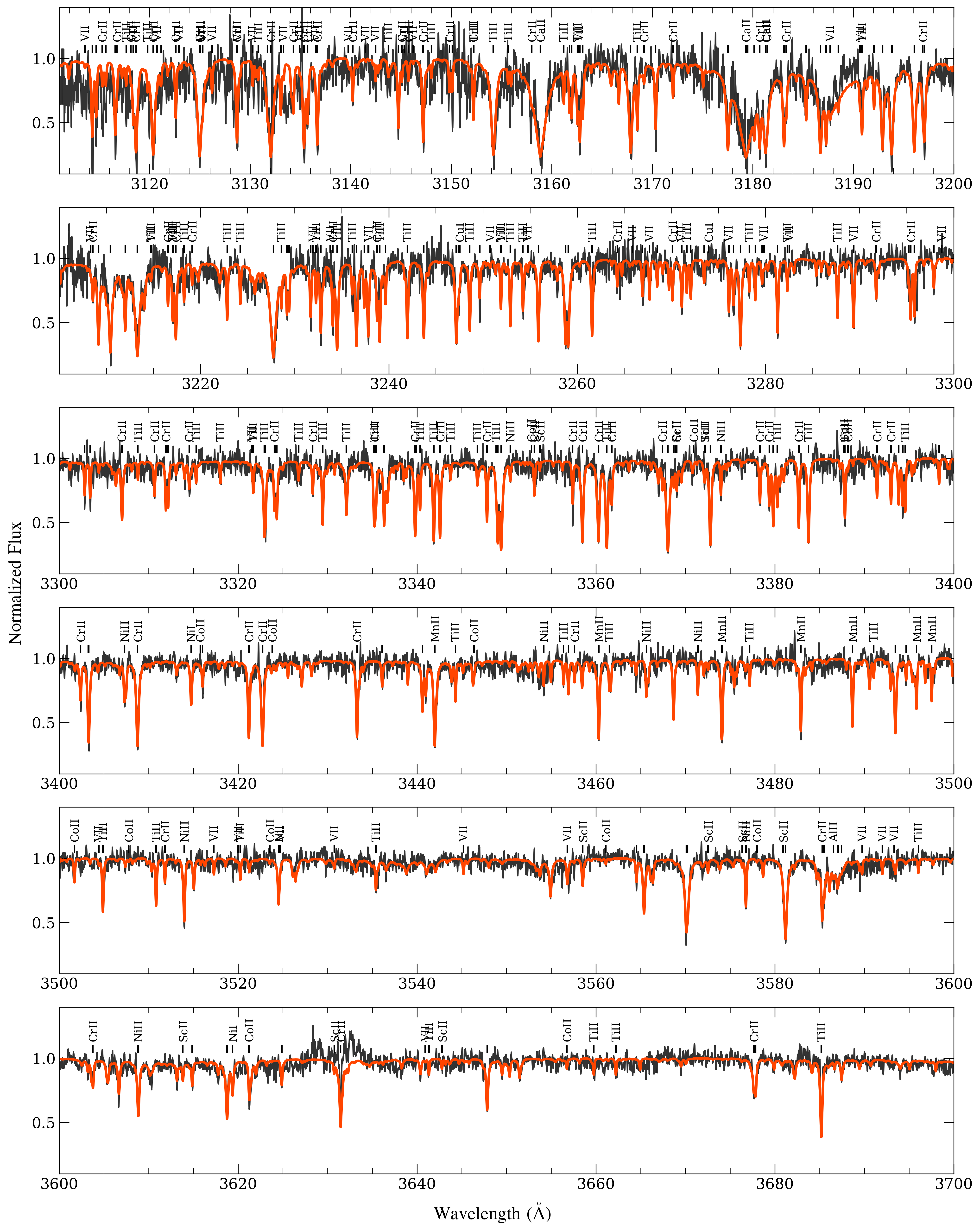}
 \caption{Best-fit model spectrum (orange) overlaid on the smoothed (five-point average window) HIRES spectrum (black) of \sdssj. The feature at 3630\,\AA\ is a data reduction artifact. For this figure, all the unlabeled lines are Fe.}
 \label{fig:fit_j0738}
\end{figure*}

\addtocounter{figure}{-1}

\begin{figure*}
 \centering
 \includegraphics[width=\linewidth]{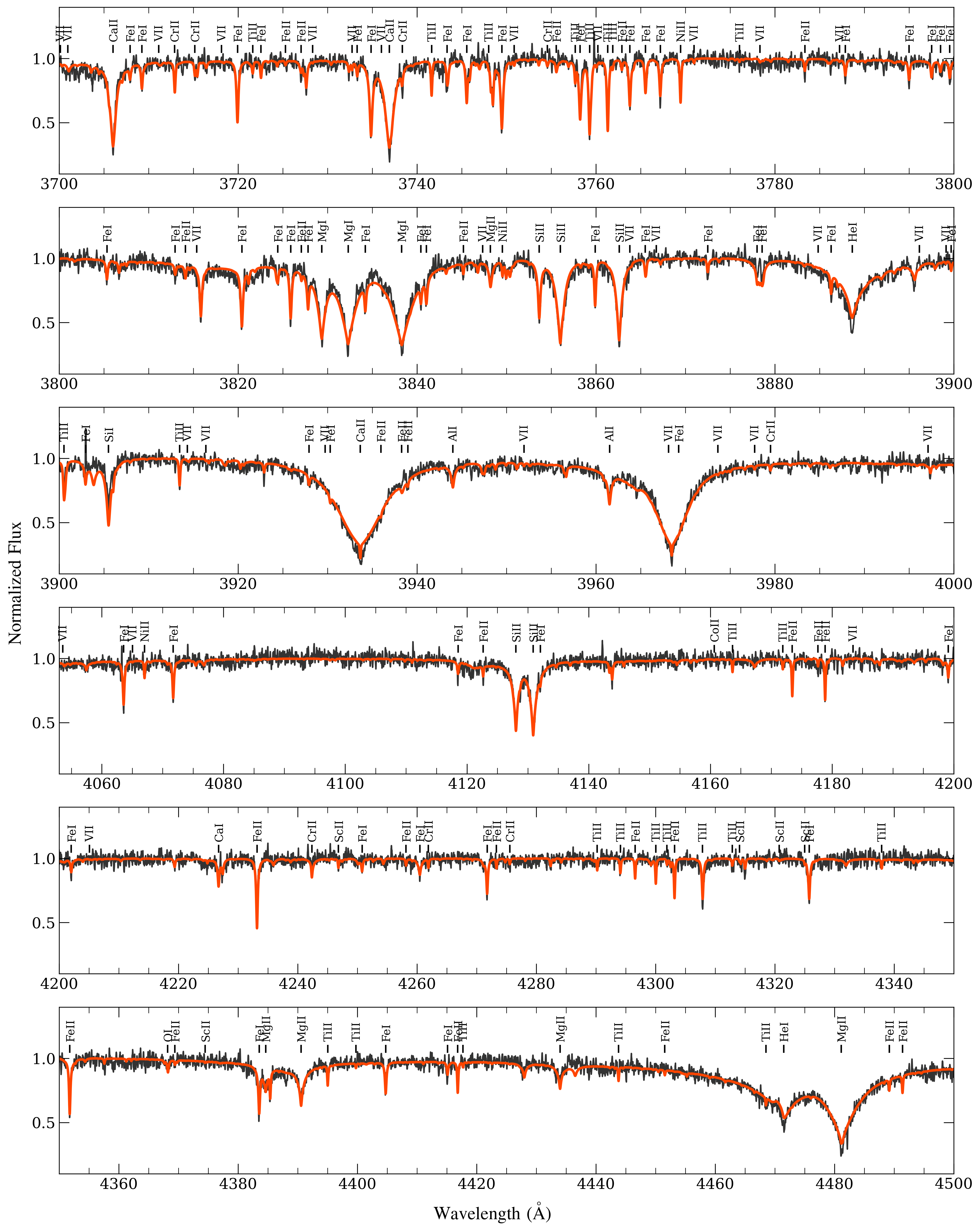}
 \caption{continued.}
 \label{fig:fit_panel02}
\end{figure*}

\addtocounter{figure}{-1}

\begin{figure*}
 \centering
 \includegraphics[width=\linewidth]{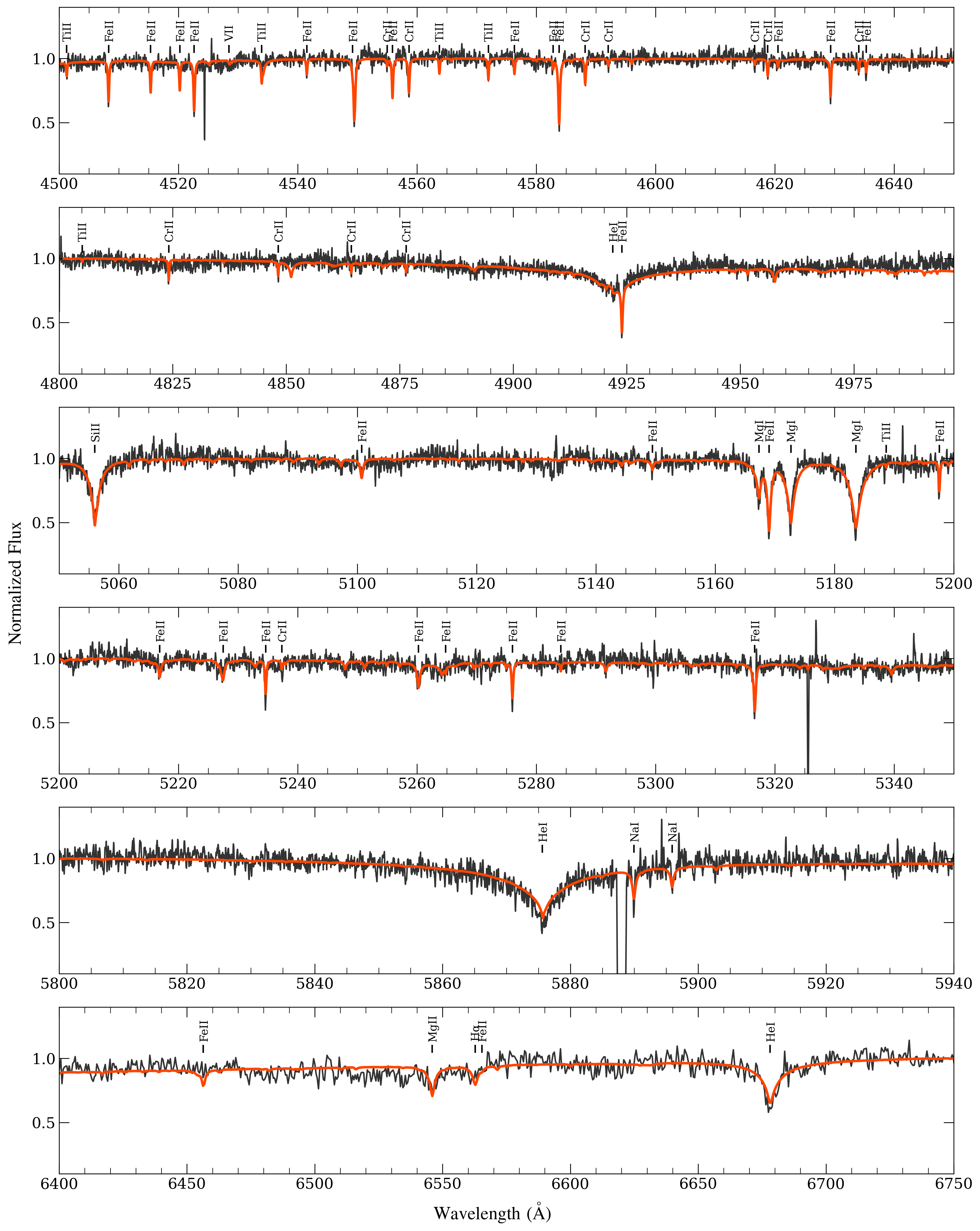}
 \caption{continued. The last panel shows the unsmoothed MagE data with our best fit model.}
 \label{fig:fit_panel03}
\end{figure*}

\begin{figure*}
 \centering
 \includegraphics[width=\linewidth]{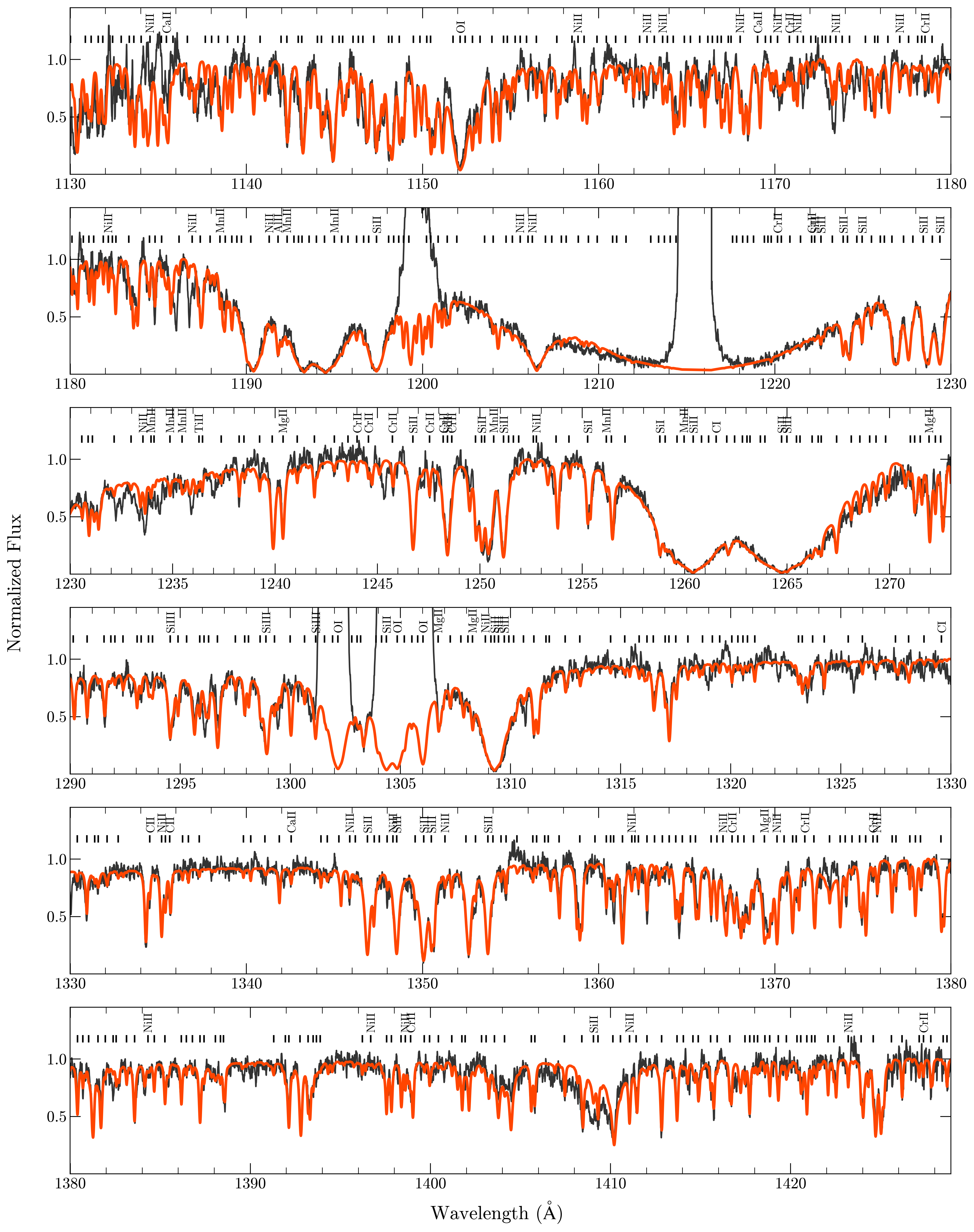}
 \caption{Best-fit model spectrum (orange) overlaid on the smoothed co-added HST/COS spectra (black) of \gd. The unlabeled lines are Fe. \label{fig:fit_gd424_uv}}
\end{figure*}

\begin{figure*}
 \centering
 \includegraphics[width=\linewidth]{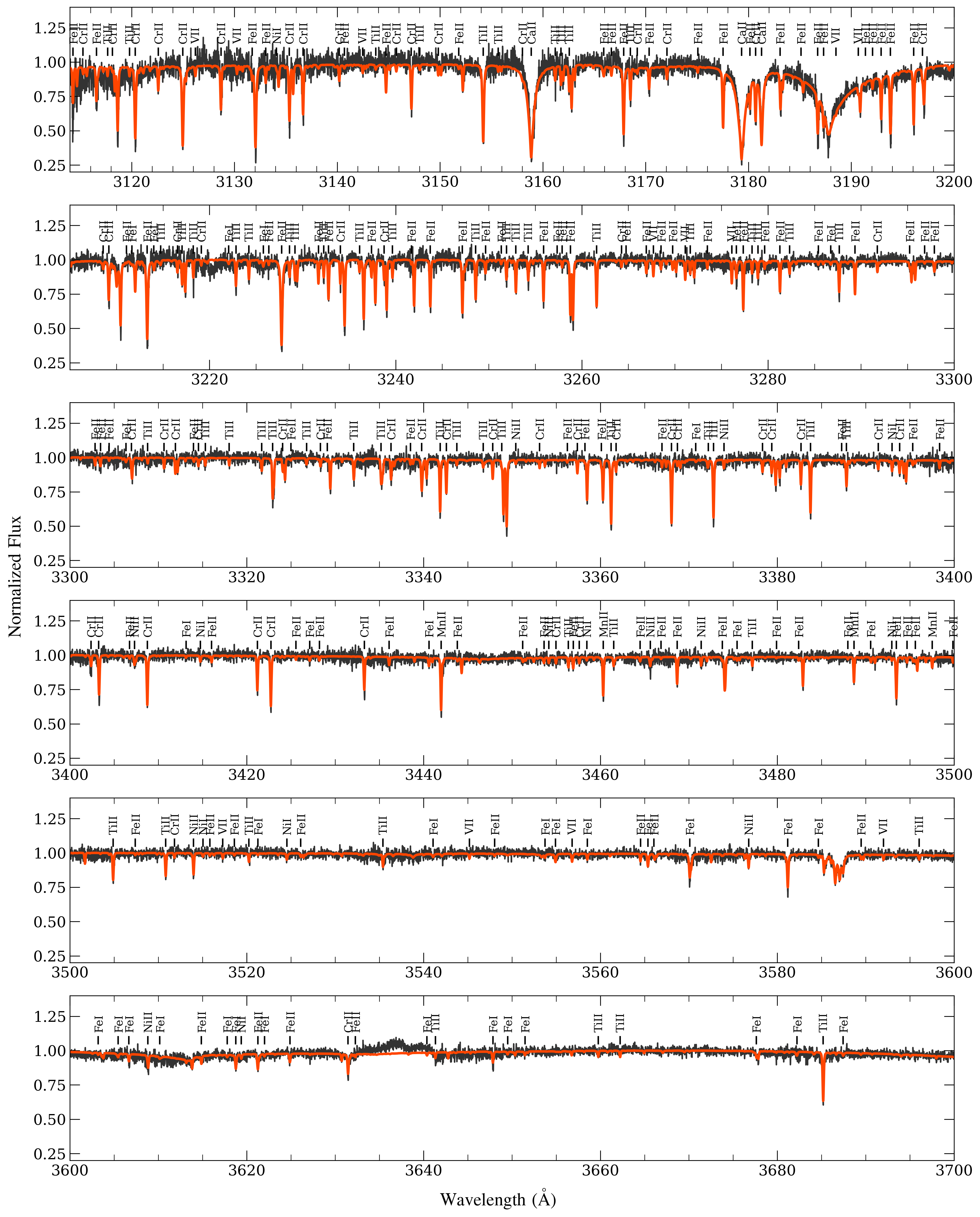}
 \caption{Best-fit model spectrum (orange) overlaid on the unsmoothed HIRES spectrum (black) of \gd. The feature at 3630\,\AA\ is a data reduction artifact. \label{fig:fit_gd424_opt}}
\end{figure*}

\addtocounter{figure}{-1}

\begin{figure*}
 \centering
 \includegraphics[width=\linewidth]{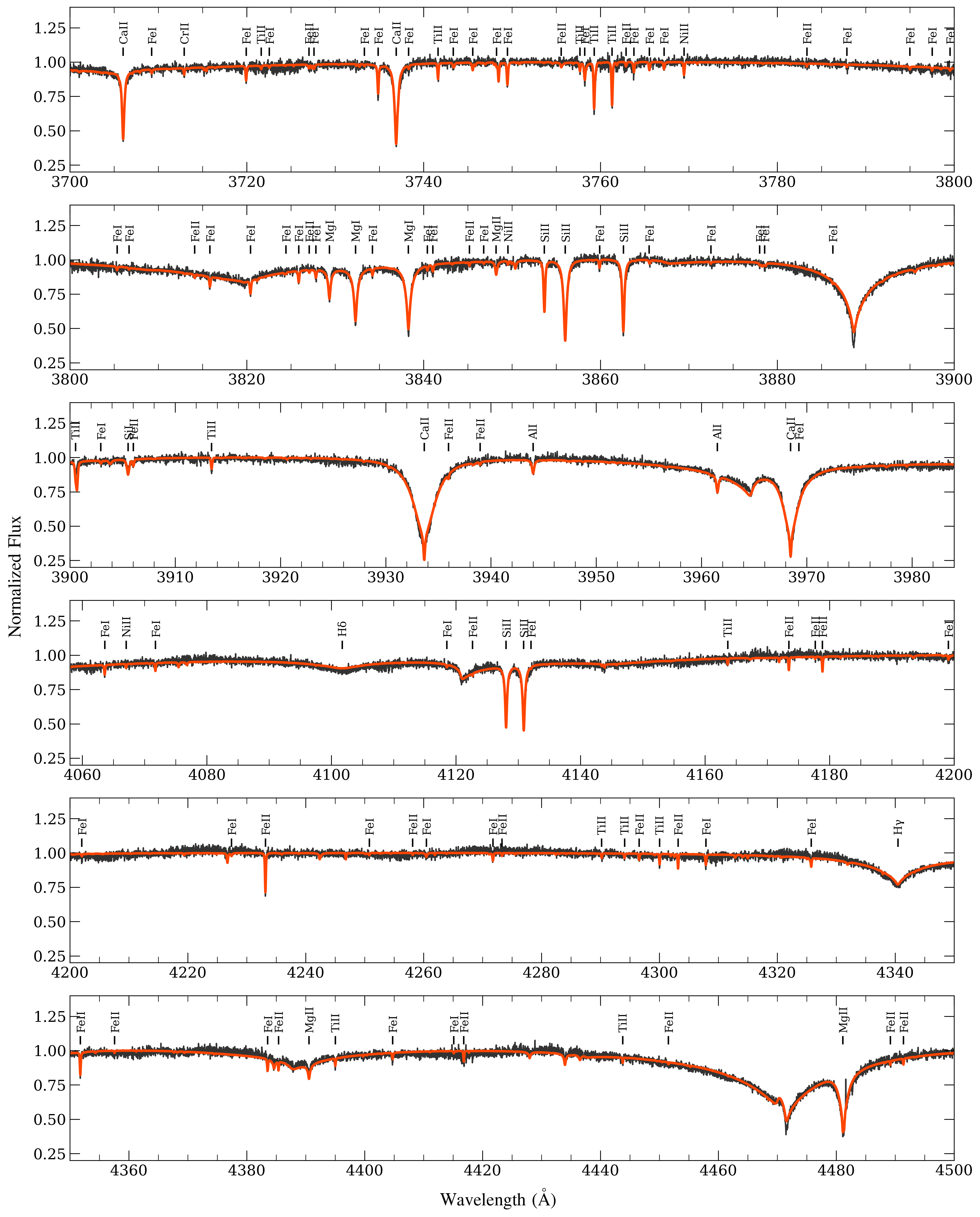}
 \caption{continued.}
\end{figure*}

\addtocounter{figure}{-1}

\begin{figure*}[ht]
 \centering
 \includegraphics[width=\linewidth]{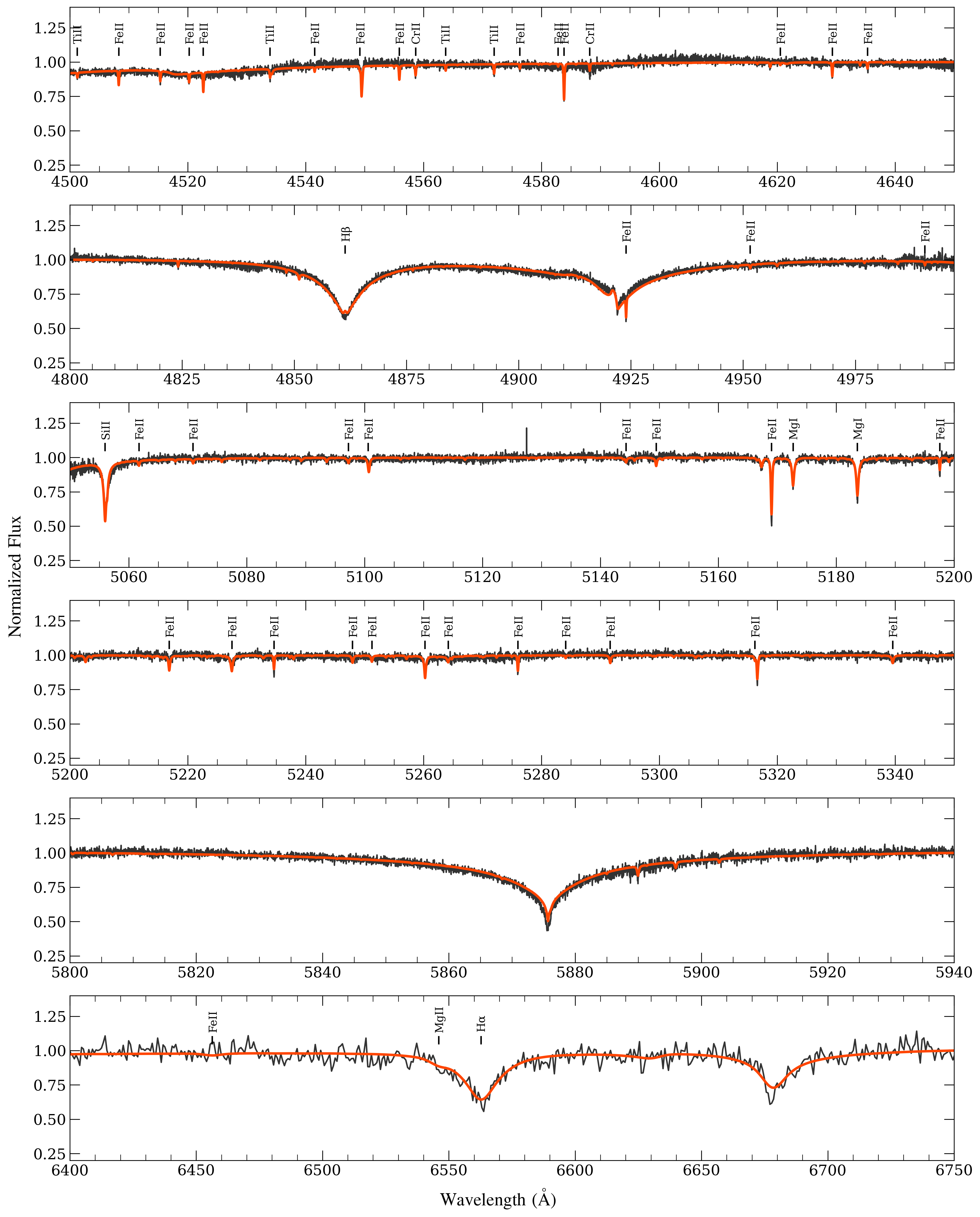}
 \caption{continued. The last panel shows the unsmoothed spectrum taken by the OSMOS instrument at the Michigan-Dartmouth-MIT Observatory \citep{kilic_100_2025} with our best fit model.}
\end{figure*}

\addtocounter{figure}{-1}

\begin{figure*}
 \centering
 \includegraphics[width=\linewidth]{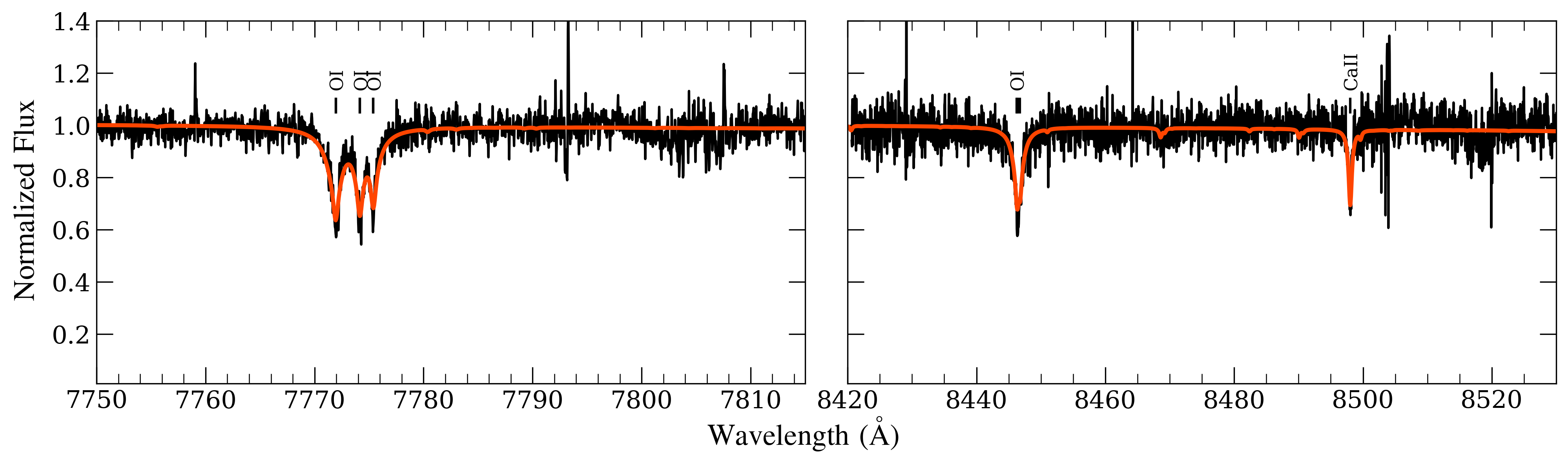}
 \caption{continued.}
\end{figure*}

\subsection{GD 424}\label{sec:gd424}
We detect V, Sc, and Na in the optical spectrum of \gd, with Na previously reported only as an upper limit by \citet{izquierdo_gd_2021}. The ultraviolet spectrum additionally reveals C, P, and S, bringing the total number of detected metals to 16. This places \gd\ alongside WD\,1145+017 \citep{le_bourdais_revisiting_2024} and GD\,362 \citep{zuckerman_chemical_2007,xu_two_2013} among the most chemically diverse polluted white dwarfs known.

We note that our model reproduces most of the observed line profiles well, including the cores of the \ion{Ca}{2} H \& K and \ion{Mg}{2} 4481\,\AA\ lines, which were not fully reproduced by \citet{izquierdo_gd_2021} (see their Figure~5). The improved agreement provides additional support for the atmospheric parameters derived in Section~\ref{ssec:revised_param}. 
Despite the revised atmospheric parameters, the optical metal-to-metal abundance ratios remain consistent within $1\sigma$ with those reported by \citet{izquierdo_gd_2021}.

Seven elements (O, Mg, Al, Si, Mn, Fe, and Ni) have independent abundance determinations from both optical and ultraviolet spectra. All agree within $1\sigma$ except oxygen, whose ultraviolet abundance is 0.41\,dex lower than the optical value, exceeding the quoted uncertainties. We discuss the implications of this discrepancy for the inferred water content of the parent body in Section~\ref{ssec:pb_gd424}.

\subsubsection{Unidentified spectral lines in the ultraviolet}
Several spectral lines in the ultraviolet spectrum are not reproduced by our model. We list their wavelengths and possible identifications in Table~\ref{tab:unid_lines}. Most are also present in WD\,1145+017, which has atmospheric parameters similar to those of \gd\ \citep[see their Figure~5]{le_bourdais_revisiting_2024}. The lines near 1233\,\AA\ were also reported as unidentified in SDSS\,J1240+6710 \citep[\teff$\sim20,000$\,K;][]{gansicke_sdss_2020}. The absorption feature on the blue side of the \ion{Fe}{2} 1410\,\AA\ line has been observed in both Ton\,345 \citep[\teff$=19,780$\,K;][]{wilson_composition_2015} and the hydrogen-rich white dwarf GALEX\,J1931+0117 \citep[\teff$=21,200$\,K;][]{Gansicke_2012_chemical}.

The recurrence of these lines across several stars suggests a common origin. Their identifications remain uncertain, but none overlaps the lines used to determine our abundances. They may arise from species or transitions missing from our models, or from inaccurate atomic data in the NIST Atomic Spectra Database \citep{NIST_ASD} or the Vienna Atomic Line Database \citep{ryabchikova_major_2015}. 

\begin{deluxetable}{lcccr}\label{tab:unid_lines}
 \tablehead{\colhead{Line (\AA)} & \colhead{Ion} & \colhead{Wavelength (\AA)} & \colhead{$\log gf$}& \colhead{E$_0$ (cm$^{-1}$)}}%& \colhead{Comment}}
 \tablecaption{Unidentified spectral lines in the UV spectrum of \gd. Wavelengths are in vacuum. We estimate an uncertainty of $0.05$\,\AA\ on our wavelength measurements. The potential ion wavelength is from the NIST Atomic Line Database \citep{NIST_ASD}.}
 \startdata
 1186.01 & \ion{Fe}{2}\tablenotemark{a} & 1186.015 & \nodata & 26,352.77\\
 & \ion{Pt}{2} & 1185.998 & \nodata & 18,097.76\\
 \hline
 1186.75 & \ion{Ga}{2} & 1186.795 &\nodata & 48,749.85\\
 & \ion{Os}{3} & 1186.7629&$-0.622$ & 23,408.63\\
 & \ion{Cu}{3} & 1186.80 & \nodata & \nodata\\
 \hline
 1202.51 & \ion{Al}{1} & 1202.467 & \nodata & 112.06\\
 & \ion{Fe}{3} & 1202.475 & \nodata & 0.00\\
 & \ion{O}{3} & 1202.512 & \nodata & 297,558.66\\
 \hline
 1232.24 & \ion{Hg}{1} & 1232.233 & \nodata & 0.00\\
 & \ion{Co}{2} & 1232.263 & $-2.8$ & 4560.79\\
 & \ion{Fe}{2}\tablenotemark{a}& 1232.157 & $-1.7$ & 27,620.\\
 \hline
 1232.50 & \ion{Br}{1} & 1232.4323 & \nodata & 3685.24\\ 
 \hline
 1234.36 & \ion{Mn}{2}&1234.30 & \nodata & 27,571.25\\
 & \ion{Fe}{2} & 1234.33725 & \nodata &23,031.28 \\
 & \ion{Fe}{2} & 1234.34663 & \nodata &26,932.73\\
 & \ion{Co}{2} & 1234.353 & $-2.5$ & 4028.99\\
 & \ion{Ti}{2} & 1234.37 & \nodata & 983.92\\
 \hline
 1235.93 & \ion{Si}{2}\tablenotemark{a} & 1235.92 &\nodata & \nodata \\
 & \ion{Cu}{2} & 1235.93 & \nodata & 69,867.99\\
 \hline
 1236.95 & \ion{Fe}{2}\tablenotemark{a} & 1236.964 & \nodata & 31,387.98\\ 
 & \ion{Ge}{2} & 1237.0580 & 0.24 & 0.000\\
 \hline
 1245.31 & \ion{Fe}{3} & 1245.239 & \nodata & 57,221.20\\
 & \ion{O}{4} & 1245.31&$-2.102$ & 570,797.00\\
 & \ion{W}{3} & 1245.326 & \nodata & 6277.81\\
 & \ion{Re}{3} & 1245.407 & $-1.202$ & 21,568.90\\
 \hline
 1247.80 & \ion{C}{1} & 1247.862 & $-1.6$ & 10,192.66\\
 & \ion{Sc}{2} & 1247.834 & \nodata & 10,944.56\\
 \hline
 1319.01 & \ion{N}{1} & 1319.00 & $-1.621$ & 28,838.92\\
 & \ion{Fe}{2} & 1319.003 & \nodata & 31,483.20\\
 & \ion{N}{1} & 1319.005 & $-1.925$ & 28,839.31\\
 & \ion{W}{3} & 1319.011 & \nodata & 29,855.75\\
 \hline
 1325.61 & \ion{Cu}{2} & 1325.515 & \nodata & 71,493.86\\
 & \ion{Os}{3} & 1325.571 & $-1.102$ & 4578.41\\
 \hline
 1330.03 & \ion{Zn}{1} & 1329.945 & \nodata & 0.00\\
 & \ion{Pt}{2} & 1330.055 & \nodata & 0.00\\
 \hline
 1382.39 & \ion{Fe}{2}\tablenotemark{a} & 1382.393 & $-2.1$ & 27,314.92\\
 & \ion{Cr}{2} & 1382.397 & \nodata & 33,694.14\\
 & \ion{I}{1} & 1382.284 & \nodata & 7602.98\\
 & \ion{Mn}{2} & 1382.30 & \nodata & 14,593.84\\
 & \ion{Re}{3} & 1382.306 & $-0.952$ & 18,392.70\\
 & \ion{Fe}{3} & 1382.489 & \nodata & 50,295.10\\
 \enddata
 \tablenotetext{a}{Line already in the model where the mismatch could be due to wrong line properties.}
\end{deluxetable}

\subsection{SDSS J0738+1835}\label{ssec:abn_j0738}
We detect the same 14 metals reported by \citet{dufour_detailed_2012}. 
Performing the full abundance analysis independently on the spectrum used in the 2012 study and on the 2025 spectrum yields abundances that agree within 0.02\,dex. The combined analysis also confirms the Na and Mn abundances, which were considered uncertain in the earlier study. Although the revised atmospheric parameters shift the absolute abundances, the metal-to-metal ratios remain consistent with the 2012 results within $1\sigma$, demonstrating the robustness of the inferred abundance pattern.

\section{Discussion} \label{sec:discussion}

The revised atmospheric parameters leave the relative abundance patterns of both stars largely consistent with previous determinations. Translating these photospheric abundances into the composition and mass of the accreted material nevertheless requires assumptions about the accretion history, metal sinking timescales, and depth of the mixed envelope. We first describe these assumptions and our analysis methods, then discuss the composition of each system and the inferred masses.

\subsection{Parent-body analysis and model assumptions}\label{ssec:pb_methods}

We compare the inferred abundance patterns with those of Solar System rocky bodies, assess the oxygen available beyond that required to form common rock-forming oxides, and use \textsc{pyllutedwd} to investigate possible formation and differentiation histories. The abundance ratios normalized to Fe are shown in Figure~\ref{fig:abn_ratios}, assuming steady-state accretion.

Helium-dominated white dwarfs have long metal sinking timescales (Tables~\ref{tab:abn_gd424} and \ref{tab:abn_j0738}), and their photospheric abundances can retain a record of accretion over an extended period. The accretion phase is therefore not uniquely determined by the observed pollution. We consider both build-up and steady-state conditions and discuss the consequences of a declining phase where relevant. During build-up, the photospheric metal ratios approximate those of the accreted material, whereas steady-state ratios must be corrected for differential sinking.

We adopt the STELUM sinking timescales with variable convective overshoot\footnote{These timescales are publicly available through the Montreal White Dwarf Database.} \citep{buchan_exogeological_2025}, but we also consider the timescale grid of \citet{koester_new_2020}, and we examine the sensitivity of the geological interpretation to the timescale grid selected. As demonstrated by \citet{buchan_exogeological_2025}, assumptions about white dwarf envelope physics can alter the relative sinking timescales and hence the inferred balance between core-like and mantle-like material, particularly in helium-dominated stars. In the comparisons considered here, the Koester timescales tend to favor more core-rich compositions than the STELUM timescales \citep{bedard_spectral_2022,buchan_exogeological_2025}. The results for each star are discussed below.

We calculate the oxygen budget by assigning oxygen to the principal rock-forming oxides, CaO, SiO$_2$, FeO, MgO, and Al$_2$O$_3$. Following \citet{rogers_seven_2024} and \citet{Badenas-Agusti_2025_Machine}, we use Monte Carlo sampling of the abundance uncertainties to determine the fraction of realizations with oxygen remaining after these oxides are formed. For the ultraviolet abundance set of \gd, we adopt the optical Ca abundance. We use FeO as the reference iron oxide and examine alternative assumptions, including metallic Fe and Fe$_2$O$_3$, where relevant. The resulting fractions describe the statistical support for a positive oxygen excess under the adopted assumptions, rather than the amount of water in the parent body.

We also analyze the abundances with \textsc{pyllutedwd}\footnote{\url{https://github.com/andrewmbuchan4/PyllutedWD_Public}} \citep{Harrison_2018_Polluted,Harrison_2021_Bayesian,Buchan_2022_Planet}, a Bayesian framework that models the composition and formation history of accreted planetary material while accounting for incomplete condensation, differentiation, and differential sinking. The calculations used here do not include P, S, Sc, V, or Mn, and do not model C at the low abundance measured in \gd. The geological interpretations therefore rely on a subset of the measured elements.

\subsection{\gd}\label{ssec:pb_gd424}

The abundance pattern of \gd\ is broadly consistent with rocky material resembling bulk Earth, but with a pronounced carbon depletion. It adds to the growing sample of polluted white dwarfs whose accreted material has broadly terrestrial elemental proportions \citep[e.g.][]{xu_chemistry_2024}, reinforcing the merging picture that Earth-like material is common among exoplanetary systems. Two aspects of the abundances require particular attention: the exceptionally low carbon abundance and the optical--ultraviolet oxygen discrepancy, which directly affects the inferred water content.

\subsubsection{An unusually low carbon abundance}\label{sssec:carbon}

The carbon-to-oxygen ratio in \gd\ is substantially lower than those of the rocky bodies used for comparison. We obtain $[\mathrm{C/O}]=-3.5$, compared with $[\mathrm{C/O}]_{\rm CI}=-1.2$ and $[\mathrm{C/O}]_{\odot}=-0.25$. The measured ratio is among the lowest reported for polluted white dwarfs \citep{Wilson_2016_carbon,rogers_seven_2024} and is approximately an order of magnitude below that of bulk Earth.

This measurement implies that the accreted parent body was exceptionally carbon-poor. Such depletion may reflect the efficient exclusion or removal of carbon from solids during planet formation, for example if the material originated in a region where carbon remained preferentially in the gas phase \citep[e.g.][]{Wilson_2016_carbon}. The abundance alone does not uniquely identify the process responsible.

Additionally, the determined carbon abundance is low enough to be explained entirely by convective dredge-up during the DB-to-DQ evolutionary phase transition of white dwarfs. The latest evolutionary tracks published in \citet{kilic_100_2025} predict an abundance compatible with our value for a $0.65\,M_\odot$ white dwarf descended from a PG\,1159 progenitor with a carbon mass fraction of 0.4 \citep[][Figure 22]{kilic_100_2025}. We therefore cannot exclude the possibility that all the detected carbon originates within the white dwarf, leaving an even smaller contribution from the accreted material.

A similarly low carbon abundance was measured in GD\,408, a DBZA white dwarf with \teff~=14,660\,K and an assumed \logg~=~8.0 \citep{desharnais_fuse_2008}. Its carbon origin remains ambiguous between dredge-up and accretion \citep{bedard2022b}. The updated evolutionary tracks of \citet{kilic_100_2025} are also consistent with dredge-up in this star for a $0.65\,M_\odot$ white dwarf and a progenitor carbon mass fraction of 0.4 or lower. A revised analysis of GD\,408, including an independent gravity constraint, would help reassess this comparison between GD 408 and \gd.

UV-optical carbon abundance discrepancies are well documented in cool DQ white dwarfs \citep{2002ApJ...568..324P,2011wdac.book...53D}. Recently, \citet{2026arXiv261202802K} proposed a possible solution where the carbon abundance in the radiative and convective layers differ. This scenario has not been established for hotter, metal-polluted atmospheres. Furthermore, most DBZ stars show Bulk-Earth-like or chondritic UV-derived carbon abundances \citep[e.g. ][]{klein_chemical_2010,Gansicke_2012_chemical, le_bourdais_revisiting_2024,rogers_silicate_2025} with rare instances of enhanced carbon compared to dry rocky objects \citep{xu_chemical_2017,melis_does_2017,2025MNRAS.543..223S,2025MNRAS.541.1377W}, arguing against a universal systematic underestimate of carbon abundances from UV lines. Finally, even a substantial upward revision of the carbon abundance in GD 424 would leave the inferred parent body carbon-poor.

Alternatively, accretion may selectively favor less volatile material, leaving carbon in an undetected circumstellar reservoir. In this scenario, the low photospheric carbon abundance would not necessarily reflect the bulk composition of the parent body. Future JWST observations could help test this scenario by searching for faint signatures of circumstellar material and constraining its composition.

\subsubsection{Hydrogen, oxygen, and water content}

\citet{izquierdo_gd_2021} interpreted the high hydrogen abundance of \gd\ as evidence for the accretion of water-rich material. Our oxygen-budget calculations give different results depending on whether the optical or ultraviolet abundances are adopted. With the optical abundances, 95.0\% and 91.9\% of the Monte Carlo realizations have a positive oxygen excess in the build-up and steady-state cases, respectively. With the ultraviolet abundances, these fractions fall to 1.9\% and 0.8\%.

The ultraviolet O/Fe ratio is consistent with bulk Earth and hence with a dry, rocky composition. The optical abundances instead give an enhanced oxygen content, with $\log(\mathrm{O/Fe})=-0.13$ and $-0.34$ in the build-up and steady-state cases, respectively, compared with $-0.33$ for CI chondrites \citep{lodders_solar_2025}. The oxygen-excess fractions depend on the assumed partitioning of iron between metallic Fe, FeO, and Fe$_2$O$_3$, but the contrast between the optical and ultraviolet results remains.

The hydrogen abundance provides complementary information, although its interpretation is also model-dependent. Comparison with calculations of convective dilution of residual hydrogen suggests that the observed abundance exceeds the predicted residual abundance by approximately 1\,dex or more \citep[see their Figure~8]{bedard_spectral_2023}. This comparison supports an accreted contribution, but the predicted hydrogen abundance itself is uncertain by about 1\,dex (A. B\'edard 2026, private communication). It depends on the initial hydrogen content and its distribution in the envelope, as well as on the treatment of overshoot and the depth of the convection zone, which is uncertain in this temperature regime \citep{koester_db_2015}. The fraction of hydrogen supplied by accretion therefore remains poorly constrained. Moreover, retained hydrogen may originate from earlier accretion events and need not have arrived with the metals currently observed.

If the optical oxygen abundance is adopted, the oxygen excess and evidence for an accreted hydrogen contribution are consistent with the water-rich interpretation proposed by \citet{izquierdo_gd_2021}. The lower ultraviolet abundance does not support the same conclusion. Assessing the reliability of the oxygen diagnostics is therefore essential.

Only a few oxygen lines are available in the COS/FUV wavelength range, near 1152.15, 1217.65, 1302.17, 1304.86, and 1306.03\,\AA. Their usefulness depends on continuum placement, data quality, and contamination by interstellar absorption or geocoronal emission. In \gd, the ultraviolet oxygen abundance relies on the 1152\,\AA\ line alone. The continuum near this line can be difficult to establish because of its proximity to the detector edge. The behavior of the spectrum between 1130 and 1140\,\AA\ in Figure~\ref{fig:fit_gd424_uv} illustrates the difficulties at the short-wavelength end, although the effect on the continuum immediately surrounding the oxygen line must be assessed separately.

The 1217\,\AA\ line lies near geocoronal Ly$\alpha$ emission and is only occasionally useful for abundance measurements; it was not used here. The triplet near 1305\,\AA\ is also affected by geocoronal emission, and interstellar absorption can contaminate its components, particularly the ground-state transition at 1302\,\AA. Reliable photospheric measurements require adequate night-only data, where the sun is below the geometric horizon resulting in no geocoronal emission, and sufficient separation between the interstellar and photospheric absorption. The available night-only spectrum of \gd\ did not allow us to use this line.

These limitations motivate a tentative preference for the optical oxygen determination, but do not establish the origin of the discrepancy or justify rejecting ultraviolet oxygen diagnostics in general. Optical--ultraviolet abundance discrepancies have been reported in other polluted white dwarfs, frequently for O, Si, and Fe \citep{Gansicke_2012_chemical,Xu_2019_compositions,rogers_sevenI_2024}. In \gd, oxygen is the only element with a significant disagreement, suggesting that its particular diagnostics deserve further investigation. Until the discrepancy is resolved, an oxygen excess remains plausible, but the water content of the parent body cannot be determined confidently.

\subsubsection{Geological interpretation and sensitivity to sinking timescales}\label{ssec:stelum-vs-koester}

For \gd, the abundance patterns inferred under build-up and steady-state assumptions are broadly similar. A progressively later declining phase would require parent-body abundance ratios increasingly different from bulk Earth.

The \textsc{pyllutedwd} calculations favor incomplete condensation at a significance of at least $3.6\sigma$ for every tested combination of optical or ultraviolet abundances and sinking-timescale grid. The inferred material has subsolar oxygen relative to refractory elements, and the incomplete condensation result persists despite the difference between the optical and ultraviolet oxygen measurements. It is therefore the geological inference for \gd\ that is most robust across the tested assumptions.

The evidence for differentiation is less stable. With the optical abundances and STELUM timescales, the analysis favors mantle-rich material at a differentiation significance of $2.1\sigma$. None of the other tested combinations of optical or ultraviolet abundances and sinking-timescale grid provides evidence for differentiation. The present data therefore do not support a firm determination of the parent body's core or mantle fraction.

These results remain conditional on the processes and elements included in the model. In particular, \textsc{pyllutedwd} does not use the measured V, Mn, S, P, or Sc abundances in these calculations. The exceptionally low carbon abundance provides an additional indication of volatile depletion, but its possible dredge-up origin prevents its direct use as a measured planetary abundance. Incorporating an appropriate upper limit on the accreted carbon contribution could provide a further constraint, although its effect on the model evidence would require explicit testing.

\subsection{\sdssj}\label{ssec:pb_sdssj}

\begin{figure}[h]
 \centering
 \includegraphics[width=0.99\linewidth]{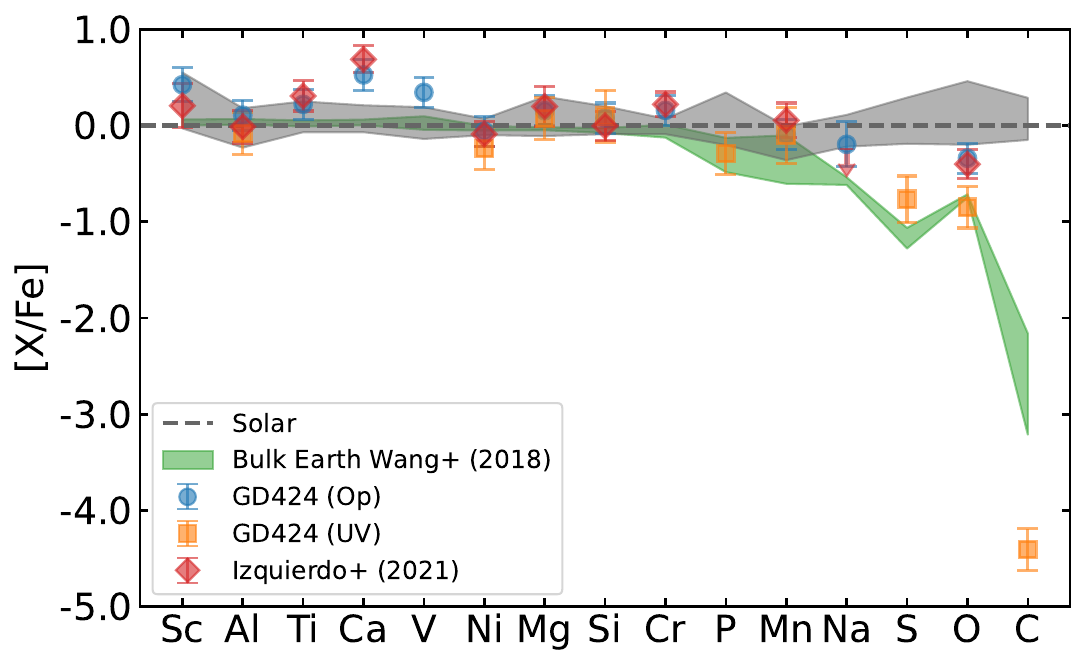}
 \includegraphics[width=0.99\linewidth]{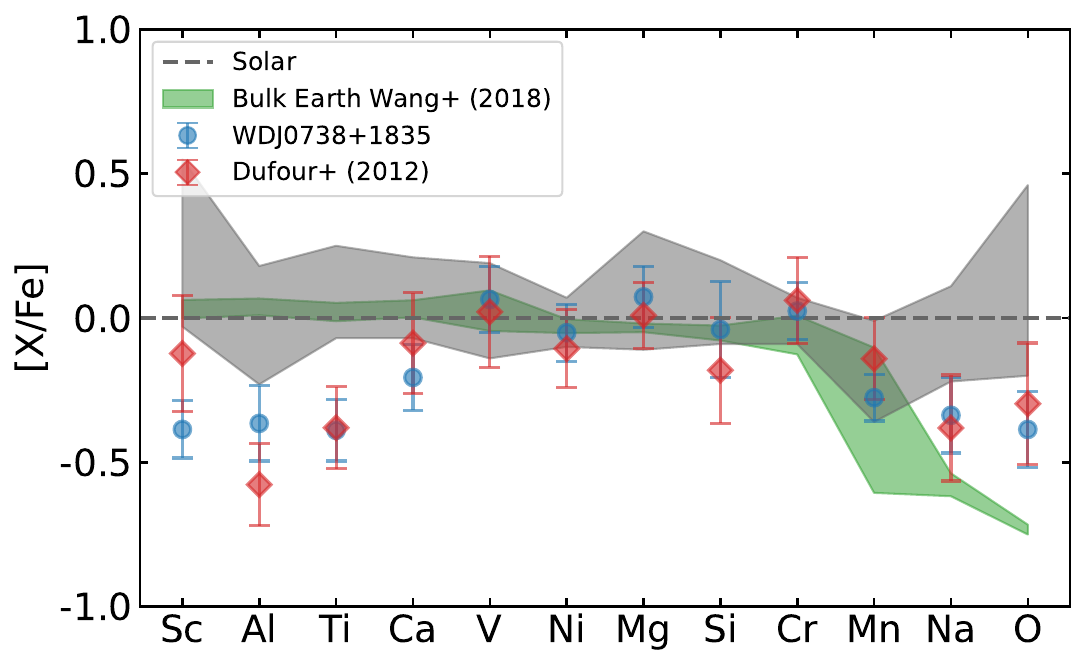}
 \caption{Abundance ratios relative to Fe, normalized to Solar \citep{lodders_solar_2025} for \gd\ (top) and \sdssj\ (bottom), assuming steady-state accretion. We plot the 95 percentile range of the abundance ratios of nearby FG main sequence stars \citep[gray region,][]{Hinkel_2014_hypatia} and the bulk Earth \citep[green region,][]{wang_elemental_2018} as well as the abundances from \citet{izquierdo_gd_2021} and \citet{dufour_detailed_2012} for comparison.}
 \label{fig:abn_ratios}
\end{figure}

The material accreted by \sdssj\ is depleted in highly refractory elements (Sc, Al, Ti, and Ca) and in the volatile or moderately volatile elements O, Na, and Mn relative to solar composition. Its O/Fe ratio is nevertheless enhanced relative to bulk Earth (Figure~\ref{fig:abn_ratios}). The depletion of refractory lithophiles relative to Fe distinguishes the abundance pattern from that expected for an unfractionated, primitive chondritic body.

The reported circumstellar dust and gas disks \citep{dufour_discovery_2010,dufour_detailed_2012} suggest ongoing accretion, favoring a build-up or steady-state interpretation. Under these two assumptions, the principal features of the abundance pattern remain similar. A declining-phase interpretation would require a larger initial enhancement of rapidly sinking elements such as Fe, Ni, Cr, and V relative to Mg and Si, potentially strengthening the case for  core-rich material.

\subsubsection{Oxygen budget and hydrogen content}

The inferred oxygen abundance is enhanced relative to bulk Earth, with $\log(\mathrm{O/Fe})=-0.17$ during build-up and $-0.39$ in steady state, close to the quoted CI-chondrite value of $-0.33$ \citep{lodders_solar_2025}. Assuming FeO, a positive oxygen excess occurs in 95.5\% and 93.9\% of the Monte Carlo realizations for build-up and steady-state accretion, respectively. If iron is instead assigned to Fe$_2$O$_3$, these fractions decrease to 93.6\% and 90.5\%.

Although these calculations favor a modest oxygen excess, assigning it entirely to water would require more hydrogen than is observed under the adopted accretion assumptions. \citet{Trierweiler_2025_Water} identified five white dwarfs with this type of mismatch between the hydrogen abundance and the amount required to explain the excess oxygen as water. 

It is plausible that other oxygen-bearing compounds, including carbon-bearing species, may contribute to the oxygen budget. A carbon constraint for \sdssj\ would therefore be valuable for interpreting its oxygen excess and overall composition. Its faint far-ultraviolet magnitude, FUV~$=19.4$, makes HST spectroscopy at the signal-to-noise ratio and resolution required for a useful abundance measurement impractical. Although low-resolution observations may be feasible, the HST/STIS low-resolution modes would not adequately characterize the diagnostic features discussed above. Future ultraviolet facilities, such as the \textit{Habitable Worlds Observatory}, could provide the sensitivity needed to investigate the volatile content of such systems \citep{xu_white_2026,dressing_early_2026}.

\subsubsection{Geological interpretation and sensitivity to sinking timescales}

The refractory depletion could be explained by several possibilities. As suggested by \citet{dufour_detailed_2012}, removal of crustal material from a differentiated parent body could deplete elements such as Sc, Al, Ti, and Ca. Alternatively, the accreted material may have formed from a chemically fractionated reservoir that did not incorporate the earliest, highest-temperature condensates, including CAI-like material. The depletion of O, Na, and Mn relative to solar composition may also reflect incomplete condensation or other volatile-loss processes. These possibilities should be distinguished from the measured abundance pattern, which is more securely established.

Using the \citet{koester_new_2020} timescales without convective overshoot, the analysis favors incomplete condensation and differentiation, with a reported significance of $4.9\sigma$, and infers a core-rich body. With the STELUM timescales, it finds evidence for neither process. This shows that like for \gd, the \textsc{pyllutedwd} geological interpretation is sensible to the adopted sinking timescales.

Thus, the revised analysis confirms the overall chemical pattern reported in 2012, but does not uniquely establish a crust-stripped or core-rich parent body. Together with the results for \gd, this comparison illustrates how uncertainties in white dwarf interior physics propagate into geological interpretations. Of the \textsc{pyllutedwd} results for the two systems, incomplete condensation in \gd\ is the only geological inference that persists across every abundance set and sinking-timescale grid tested here.

\subsection{Mass of the accreted material and systematic uncertainties}\label{ssec:accreted_mass}

The abundances also constrain the mass of planetary material currently retained in the white dwarf photosphere. This inventory depends directly on the adopted convection zone mass and should be distinguished from the total mass accreted over an event or the original parent-body mass, since some material may already have sunk below the photosphere. We quote equivalent spherical radii for an assumed density of $2.1\,\mathrm{g\,cm^{-3}}$ to illustrate the scale of the retained material.

For \gd, an accreted mass of $4.39\times10^{23}$\,g corresponds to an equivalent radius of approximately 370\,km, about 100\,km smaller than that of Ceres. For \sdssj, the inferred mass is $2.61\times10^{24}$\,g, or approximately $2.8\,M_{\rm Ceres}$, using a Ceres mass of about $0.9\times10^{24}$\,g. This is nearly four times the mass reported by \citet{dufour_detailed_2012} and corresponds to an equivalent radius of approximately 665\,km, compared with about 400\,km in the earlier study. The retained mass alone is therefore comparable to that of a dwarf planet or large moon, rather than a typical asteroid of roughly a few hundreds of  kilometers in size.

The increase for \sdssj\ is driven primarily by the treatment of mixing in the stellar envelope, rather than by the revised atmospheric parameters alone. We use the updated convection zone masses of \citet{buchan_exogeological_2025}, available through the Montreal White Dwarf Database \citep{dufour_montreal_2017}. These calculations include mixing beyond the formal convection-zone boundary. The adopted overshoot treatment draws on the three-dimensional simulations of \citet{cunningham_convective_2019} for hydrogen envelopes, with a similar prescription extended to helium envelopes. Depending on effective temperature, convective overshoot can deepen the convection zone mass by about 1--2\,dex and resulting in a similar increase in the inferred metal mass.

For comparison, applying the updated mixing prescription at the 2012 atmospheric parameters gives $\log q=-5.979$ and a metal mass of $1.8\times10^{24}$\,g, corresponding to an equivalent radius of approximately 585\,km. This comparison indicates that much of the increase relative to the original estimate arises from the adopted interior physics, with the revised atmospheric solution accounting for a smaller additional change.

Atmospheric composition introduces another uncertainty. \citet{cukanovaite_calibration_2019} found that including hydrogen and metals can reduce the convection-zone mass by 0.31\,dex for a 14,000\,K helium-rich white dwarf with $\log(\mathrm{H/He})=-5.0$ and metal abundances comparable to those of \sdssj. Applying a reduction of this size to our estimate would lower the retained metal mass to approximately $1.3\times10^{24}$\,g and the equivalent radius to about 525\,km. This is an illustrative sensitivity estimate rather than a self-consistent recalculation for the exact parameters and composition of \sdssj.

The estimated effect of convective overshoot is larger than this composition-dependent correction, but both demonstrate that the inferred mass depends on the treatment of envelope mixing. To account for convective overshoot and atmospheric composition, we adopt an approximate systematic uncertainty of $10^{24}$\,g on the metal mass estimate for \sdssj.

The equivalent radii also depend on the assumed bulk density, scaling as $\rho^{-1/3}$. These estimates therefore establish the substantial mass scale of the retained planetary material, while the precise parent-body mass and size remain dependent on the mixing prescription, accretion history, and assumed density. We caution against interpreting the inferred accreted masses for polluted white dwarfs without accounting for the uncertainties discussed in this section.

\section{Conclusion}\label{sec:conclusion}

We revisited the atmospheric parameters and elemental abundances of the heavily polluted helium-dominated white dwarfs \sdssj\ and \gd\ using Gaia astrometry, updated Keck HIRES spectroscopy, GALEX photometry, and, for \gd, HST/COS ultraviolet spectroscopy. The revised atmospheric parameters differ significantly from previous determinations. For \sdssj, the Gaia parallax provides an independent constraint that was unavailable to the earlier spectroscopic analyses, whose restricted parameter search excluded our new solution. For \gd, the difference primarily reflects the inclusion of GALEX photometry and the exclusion of the unreliable SDSS $u$-band measurement.

Our photometric tests demonstrate the importance of ultraviolet coverage for constraining \teff. Without GALEX, the formal temperature uncertainties range from 835 to 2450\,K, and the fitted temperatures can differ by more than 2000\,K depending on the optical dataset chosen. Including the FUV and NUV measurements reduces these uncertainties to 175--245\,K and improves consistency between optical datasets. The ultraviolet fluxes provide greater temperature sensitivity than optical photometry alone, provided that metal line blanketing is included in the models. These results motivate revisiting analyses for which GALEX measurements were available but omitted or unavailable at the time of the analysis.

Despite the changes in atmospheric parameters, the optical metal-to-metal abundance ratios remain consistent with previous determinations within $1\sigma$ for both stars. The overall abundance patterns are therefore more robust than the absolute abundances to the parameter revisions considered here. This agreement does not, however, imply that every interpretation of the parent bodies is equally secure.

For \gd, the detection of V, Sc, and Na in the optical and C, P, and S in the ultraviolet brings the total number of detected metals to 16, placing it alongside GD\,362 and WD\,1145+017 among the most chemically diverse polluted white dwarfs known. The exceptionally low carbon abundance implies strongly carbon-depleted planetary material. Indeed, the measured abundance is low enough to be explained entirely by convective dredge-up during the DB-to-DQ transition, allowing the accreted carbon contribution to be even smaller. The observed carbon abundance should therefore be treated as an upper limit on that contribution.

The overall abundance pattern of \gd\ resembles bulk-Earth-like rocky material. Incomplete condensation is favored by \textsc{pyllutedwd} for every tested combination of optical or ultraviolet abundances and sinking-timescale grid, whereas evidence for differentiation depends on the adopted assumptions. The water content remains uncertain because the ultraviolet oxygen abundance is 0.41\,dex lower than the optical value. The optical measurements favor a positive oxygen excess, while the ultraviolet measurements are consistent with a dry, rocky composition. Resolving this discrepancy is necessary to assess whether the material currently being accreted is water-rich.

For \sdssj, the revised analysis confirms the depletion of refractory lithophiles and moderately volatile elements relative to solar composition. Removal of crustal material remains a possible explanation, but the geological interpretation is not unique. In particular, \textsc{pyllutedwd} favors differentiation at $4.9\sigma$ with the Koester sinking timescales, whereas this evidence disappears with the STELUM timescales. The modest oxygen excess also cannot be straightforwardly attributed to water, since the observed hydrogen content is insufficient under the adopted assumptions. These results illustrate how a stable abundance pattern can nevertheless support different parent-body interpretations depending on the treatment of stellar physics.

The updated mixed-envelope mass yields an accreted metal mass of $2.61\times10^{24}$\,g for \sdssj, approximately $2.8\,M_{\rm Ceres}$ and nearly four times the value reported in the earlier analysis. Most of this increase arises from the revised treatment of envelope mixing rather than from the atmospheric parameter changes alone. Although the abundances establish a substantial mass scale for the accreted material, the precise mass remains sensitive to the treatment of convective overshoot and atmospheric composition. Together with the dependence of the geological results on sinking timescales, this reinforces the importance of accounting for uncertainties in white dwarf interior models discussed by \citet{buchan_exogeological_2025}.

The agreement of the relative abundances in these two stars is encouraging, but does not establish that polluted white dwarf analyses are reproducible across different atmosphere codes, fitting methods, or atmospheric conditions. A systematic comparison using common observational data is needed to separate the effects of model physics, parameter determination, and abundance-fitting procedures. Such a study should span effective temperature, pollution level, and both hydrogen- and helium-dominated atmospheres, testing the consistency of absolute abundances, abundance ratios, and the planetary interpretations derived from them. This provides the motivation for a subsequent study aimed at establishing which conclusions are reproducible and quantifying the systematic uncertainties that must accompany population studies of extrasolar planetary material.

\begin{acknowledgments}
 
ELB wishes to thank A. B\'{e}dard for insightful discussions on white dwarf spectral evolution. We also thank B. Zuckerman for his support in obtaining the HST/COS spectrum for GD 424.
ELB acknowledges funding from the Fonds de recherche du Qu\'{e}bec (\url{https://doi.org/10.69777/2000278}). This work was supported by grant 377645 (\url{https://doi.org/10.69777/377645}) from the Fonds de recherche du Qu\'{e}bec and by the Center for research in astrophysics of Qu\'{e}bec (AstroQu\'{e}bec). AMB received funding from the European Research Council under the European Union's Horizon 2020 research and innovation program number 101002408.
Some of the data presented herein were obtained at Keck Observatory, which is a private 501(c)3 non-profit organization operated as a scientific partnership among the California Institute of Technology, the University of California, and the National Aeronautics and Space Administration. The Observatory was made possible by the generous financial support of the W. M. Keck Foundation. The raw Keck Observatory date presented herein, once public, can be accessed from the Keck Observatory Archive (KOA), which is operated by the W. M. Keck Observatory and the NASA Exoplanet Science Institute (NExScI), under contract with the National Aeronautics and Space Administration. The authors wish to recognize and acknowledge the very significant cultural role and reverence that the summit of Maunakea has always had within the Native Hawaiian community. We are most fortunate to have the opportunity to conduct observations from this mountain. This work has made use of the Montreal White Dwarf Database.
This work has made use of the VALD database, operated at Uppsala University, the Institute of Astronomy RAS in Moscow, and the University of Vienna.
\end{acknowledgments}

\vspace{5mm}
\facilities{Gaia, GALEX, HST(COS), Keck(HIRES), MAST, MMT(Blue channel spectrograph), MWDD, PS1, Sloan}

\bibliography{references}
\bibliographystyle{aasjournalv7.1}

\end{CJK*}
\end{document}